\documentclass[12pt]{article}
\usepackage{amsmath,amssymb,bm,hyperref,graphicx,xcolor}
\usepackage[paper=letterpaper,margin=.85in]{geometry}
\usepackage[export]{adjustbox}
\usepackage{cancel}

\usepackage{amsmath,amssymb}
\usepackage{braket}
\usepackage{graphicx}
\usepackage{pgfplots}
\usepackage{tikz}
\usetikzlibrary{decorations.pathmorphing,intersections}
\usetikzlibrary{arrows.meta,calc,decorations.pathmorphing,positioning,shapes.geometric}

\usepackage{caption}
\newsavebox{\wormholetablebox}

\renewcommand{\i}{\mathrm{i}}
\renewcommand{\d}{\mathrm{d}}
\def\tr{\text{Tr}}
\def\x{\bm{x}}

\newcommand{\be}{\begin{equation}}
\newcommand{\ee}{\end{equation}}
\renewcommand{\tilde}{\widetilde}
\renewcommand{\i}{\mathrm{i}}
\renewcommand{\d}{\mathrm{d}}

\numberwithin{equation}{section}

\def\tr{\text{Tr}}
\def\Tr{\text{Tr}}

\numberwithin{equation}{section}

\newcommand{\DoubleCone}{%
\begin{tikzpicture}[scale=.65,baseline=(current bounding box.center),
  line width=.6pt,line cap=round,line join=round]
  \fill[blue!8] (-1.3,.72)--(1.3,-.72)--(1.3,.72)--(-1.3,-.72)--cycle;
  \draw (-1.3,.72)--(1.3,-.72) (-1.3,-.72)--(1.3,.72);
  \draw (-1.3,0) ellipse (.22 and .72);
  \draw (1.3,0) ellipse (.22 and .72);
  \draw[red!43,densely dashed] (.72,0) ellipse (.13 and .399);
  \node[red!65,right,inner sep=1pt,font=\scriptsize] at (.87,0) {$a$};
\end{tikzpicture}}

\newcommand{\ETHWormhole}{%
\begin{tikzpicture}[scale=.65,baseline=(current bounding box.center),
  line width=.6pt,line cap=round,line join=round,font=\scriptsize]
  \fill[blue!8] (-1.3,.72)
    .. controls (-.45,.42) and (.45,.42) .. (1.3,.72)
    --(1.3,-.72)
    .. controls (.45,-.42) and (-.45,-.42) .. (-1.3,-.72)--cycle;
  \draw (-1.3,.72).. controls (-.45,.42) and (.45,.42)..(1.3,.72);
  \draw (-1.3,-.72).. controls (-.45,-.42) and (.45,-.42)..(1.3,-.72);
  \draw (-1.3,0) ellipse (.22 and .72);
  \draw (1.3,0) ellipse (.22 and .72);
  \draw[red!55] (-1.11,.32)--(1.49,.32);
  \draw[teal!65] (-1.11,-.32)--(1.49,-.32);
  \foreach \x in {-1.11,1.49}{
    \fill[red!55] (\x,.32) circle (1.3pt);
    \fill[teal!65] (\x,-.32) circle (1.3pt);}
  \draw[orange!40,densely dashed] (0,0) ellipse (.17 and .495);
  \node[orange!70,right,inner sep=1pt] at (.20,0) {$b$};
  \node[red!65,left] at (-1.52,.32) {$V$};
  \node[red!65,right] at (1.52,.32) {$V$};
  \node[teal!65,left] at (-1.52,-.32) {$W$};
  \node[teal!65,right] at (1.52,-.32) {$W$};
\end{tikzpicture}}

\newcommand{\SaadWormhole}{%
\begin{tikzpicture}[scale=.34,baseline=(current bounding box.center),
  line width=.5pt,line cap=round,line join=round,font=\scriptsize]
  \filldraw[fill=blue!8] (0,0) ellipse (3 and 1.15);
  \draw[orange!40,densely dashed] (0,-.02) ellipse (2.12 and .73);
  \fill[blue!8] (-1.35,.05)
    .. controls (-1.35,2.85) and (1.35,2.85)..(1.35,.05)
    --(.65,.05).. controls (.65,1.65) and (-.65,1.65)..(-.65,.05)--cycle;
  \draw (-1.35,.05).. controls (-1.35,2.85) and (1.35,2.85)..(1.35,.05);
  \draw (-.65,.05).. controls (-.65,1.65) and (.65,1.65)..(.65,.05);
  \draw (-1.58,.20).. controls (-1.40,-.18) and (-.65,-.22)..(-.43,.17);
  \draw (.43,.17).. controls (.65,-.22) and (1.40,-.18)..(1.58,.20);
  \node[orange!70,below,inner sep=1pt] at (1.25,-.61) {$b$};
 \draw[black,line width=.8pt]
    (-3,0)
    .. controls (-2.2,-.4) and (-1,-.4) .. (-1,.05)
    .. controls (-1,2.25) and (1,2.25) .. (1,.05)
    .. controls (1,-.4) and (2.2,-.4) .. (3,0);
      \fill[black] (-3,0) circle[radius=2pt];
  \fill[black] (3,0) circle[radius=2pt];
  \node[black,left,inner sep=2pt] at (-3,0) {$\mathcal{O}$};
  \node[black,right,inner sep=2pt] at (3,0) {$\mathcal{O}$};
  \draw[red!65,line width=.6pt]
    (0,2.15) .. controls (-.34,2.10) and (-.34,1.30) .. (0,1.25);
  \draw[red!65,line width=.6pt,densely dashed]
    (0,1.25) .. controls (.34,1.30) and (.34,2.10) .. (0,2.15);
  \node[red!65,above,inner sep=2pt] at (0,2.15) {$s$};
\end{tikzpicture}}

\begin{document}
\thispagestyle{empty}

\vspace*{2.5cm}
\begin{center}

{\bf {\LARGE More on the handle-disk wormhole}}\\

\begin{center}

\vspace{1cm}

{\bf Douglas Stanford$^1$ and Zhenbin Yang$^2$}\\
 \bigskip \rm

\bigskip

{${}^1$  Leinweber Institute for Theoretical Physics, Stanford University, Stanford, CA 94305, USA}
\,\vspace{0.5cm}\\
{${}^2$ Chen-Ning Yang Institute for Advanced Study, Tsinghua University, Beijing 100084, China}

\rm
  \end{center}

\vspace{2.5cm}
{\bf Abstract}
\end{center}
\begin{quotation}
\noindent

The handle-disk is a 2d topology of genus one with a single $S^1$ boundary. It has had two applications in quantum black hole physics. First, Saad showed that it gives a non-decaying contribution to late time thermal correlation functions in JT gravity. Second, it was proposed to mediate a process in which a smooth horizon can tunnel to a firewall. In this paper we comment on both applications. 

We explain the classical solution underlying Saad's computation, which makes it possible to generalize beyond JT and to explore corrections due to matter fluctuations. We interpret these as corrections to the eigenstate thermalization hypothesis.

We discuss subtleties with the firewall tunneling interpretation. In particular, we show that the spatial slice picked out by the Penington-Witten min-cut prescription does not tunnel to a firewall. We make some further comments on min-cut and on the challenge of defining the infalling observer.

\end{quotation}

\newpage 
 
\setcounter{page}{2}
\tableofcontents

\newpage

\section{Introduction}
Spacetime wormholes provide a geometrical description for the late-time physics of quantum black holes, including both random matrix spectral statistics and the Eigenstate Thermalization Hypothesis (ETH). For example, the double cone geometry \cite{SaadShenkerStanford:2018,ChenIvoMaldacena:2024} is a simple on-shell solution of Einstein gravity that explains long-range eigenvalue repulsion, diagnosed by the ``ramp'' in the spectral form factor. In the presence of matter operator insertions, a similar wormhole solution, which we refer to as the ETH wormhole \cite{Stanford:2020wkf,Chandra:2022bqq,Jafferis:2022uhu,Sasieta:2023} captures the Gaussian statistics of matrix elements. More broadly, spacetime wormholes have provided geometric mechanisms for several phenomena in black hole physics, ranging from the Page curve of Hawking radiation \cite{Almheiri:2019qdq, Penington:2019kki} to the late time behavior of correlation functions \cite{Saad:2019pqd}.\footnote{See also \cite{ Chen:2020ojn, Hsin:2020mfa, Stanford:2021bhl, Iliesiu:2021ari, BahChenMaldacena:2023}.} 

In JT gravity, Saad \cite{Saad:2019pqd} showed that the handle-disk geometry leads to a ramp in the late time two-point function. The original construction of the Saad wormhole relies on a full quantum gravity treatment in JT gravity, which does not admit a straightforward generalization. In this work, we study a classical solution that underlies Saad's work. The starting point is a geometry that solves the gravitational equations of motion everywhere except at conical defects whose total periodicity is purely Lorentzian. If a pair of these singularities have appropriately matched periodicities, we can glue them together through a double cone geometry, thereby producing an on-shell solution with a different spacetime topology. We apply this double cone gluing procedure to construct the Saad wormhole beyond JT gravity. This provides a universal geometric explanation for the ramp in the late time two-point function, consistent with random matrix universality.

While wormhole geometries capture the universal late time behavior, corrections from bulk matter fields provide further insights into the timescales at which random matrix universality emerges \cite{SaadShenkerStanford:2018,Jafferis:2022uhu,Jafferis:2022wez, deBoer:2024mqg, Abdalla:2026epp}.
A prediction of wormhole physics is that the onset of random matrix universality occurs at different timescales for different observables, governed by their distinct matter loop corrections. For the double cone wormhole, matter fluctuations relate the Thouless energy governing the onset of the spectral form factor ramp to the lowest quasinormal frequency of the system \cite{ChenIvoMaldacena:2024}. For the ETH wormhole, the suppression of matter loop corrections introduces additional timescales associated with operator scrambling  \cite{Stanford:2020wkf}, which govern the onset of universal ETH statistics. We investigate how these timescales combine in the Saad wormhole, where matter loops wrapping different cycles lead to distinct corrections to random matrix universality. We propose microscopic interpretations of these corrections in terms of correlations between operator matrix elements and energy eigenvalues.

In the final section, we make some comments on a second application of the handle-disk wormhole -- to the typical state firewall problem \cite{Almheiri:2013hfa}. It was proposed in \cite{Stanford:2022fdt} (see also \cite{Iliesiu:2021ari,Blommaert:2024ftn,Iliesiu:2024cnh}) that this topology mediates tunneling between a black hole and a firewall. However, this proposal depends on a choice of how to define the infalling observer. We show that with a different choice, based on the min-cut prescription of Penington and Witten \cite{Penington:2023dql}, the black hole does not tunnel to a firewall (at least at leading handle-disk order). To reconcile this with the typical state firewall paradox, we point out that simple operators in the min-cut gauge do not commute with the $\alpha$ parameters. This makes the effective entropy infinite, so the typical state firewall paradox does not apply. But it also casts doubt on the physical significance of such operators. The problem of defining the infaller, and of analyzing their experience in a typical state, remains open.

\clearpage
\section{Saad wormhole}\label{sec:Saad}
In this section, we will explain how to construct a classical solution that contributes to the late time two point function, following the analysis in quantum JT gravity by Saad \cite{Saad:2019pqd}. 

We will work with a general two-dimensional dilaton gravity theory (with asymptotically AdS boundary conditions), coupled to bulk matter:
\begin{equation}
I = -\int \d^2 x \sqrt{g}\left[\frac{\phi}{4\pi} R + \mathcal{T}(\phi)\right] + \text{bdy terms} + \int\d\ell \,m(\phi).
\end{equation}
The final term on the RHS is the worldline action for a matter particle, and we are allowing a general dilaton-dependent mass \cite{BahChenMaldacena:2023}. This setup could arise from a higher-dimensional gravity problem, with matter that is homogeneous in the extra dimensions.

The solution is based on combining two geometries: the backreacted $t = 0$ two point function geometry, and the double cone wormhole.

\subsection{Review: the backreacted two point function geometry}\label{sec:2ptgeometry}
This geometry was previously studied in \cite{KourkoulouMaldacena:2017,LamMertensTuriaciVerlinde:2018,GoelLamTuriaciVerlinde:2019,Sasieta:2023,BahChenMaldacena:2023}. Before reviewing the construction, it will be helpful to have in mind the thermodynamic relationship between energy and temperature, and to study the small modification to this when a two point function is inserted. 

For a system with entropy $S(E)$ as a function of energy $E$, the thermal partition function is
\begin{equation}\label{intZ}
Z(\beta) = \int \d E \, e^{S(E) - \beta E}.
\end{equation}
The saddle point equation for $E$ is $S'(E) = \beta$. In the microcanonical (fixed energy) ensemble, this equation determines the inverse temperature as a function of energy, $\beta_E = S'(E)$. Now, let $\mathcal{O}$ be an operator, with a two point function $\langle \mathcal{O}\mathcal{O}\rangle_E \equiv \langle E|\mathcal{O}_L\otimes \mathcal{O}_R|E\rangle$ that depends on the energy. If we insert this into the integral (\ref{intZ}), the saddle point equation will become
\begin{equation}
S'(E) + \partial_E \log \langle\mathcal{O}\mathcal{O}\rangle_E =  \beta.
\end{equation}
This biases the thermal state a little bit towards higher energies, because the two point function is larger for higher energies. To preserve the same energy, we can increase $\beta$ a little bit to compensate:
\begin{equation}\label{deltabeta}
\beta = \beta_E + \delta\beta, \hspace{20pt}\delta\beta = \partial_E\log \langle \mathcal{O}\mathcal{O}\rangle_E.
\end{equation}

Let's now discuss the same thing in dilaton gravity. The saddle point for the thermal partition function is a disk with metric
\begin{equation}
\d s^2 = f(\phi) \d\tau^2 + \frac{\d\phi^2}{f(\phi)},
\qquad f(\phi)=4\pi\left[\mathcal{E}(\phi) - \mathcal{E}(\phi_h)\right],
\qquad \mathcal{E}'(\phi) = \mathcal{T}(\phi),
\qquad \tau\sim \tau + \beta.
\end{equation}
Here $\phi_h$ is the value of the dilaton at the horizon (the center of the disk). The inverse temperature, entropy, and energy are
\begin{equation}
\beta = \frac{1}{\mathcal{T}(\phi_h)}, \hspace{20pt} S = \phi_h, \hspace{20pt} E = \mathcal{E}(\phi_h).
\end{equation}
The geometry for the backreacted two point function is obtained by gluing two such solutions together across the worldline of the backreacted matter. We are interested studying this in the microcanonical ensemble with fixed energy, and in the symmetric special case where the energies on the two sides are equal. The solution is constructed as sketched below:
\begin{equation}\label{gluingFig}
  \adjustbox{margin=1pt,valign=c}{%
\begin{tikzpicture}[
    region fill/.style={fill=black!7,draw=none},
    geometry arc/.style={draw=black,line width=1.1pt,line cap=round},
    matter line/.style={draw=red!70!black,line width=1.5pt,line cap=round},
    arc measurement/.style={draw=black,line width=0.6pt,line cap=round}
  ]
  \def\matterhalfheight{1.35}
  \def\leftarcsweep{250}       
  \def\rightarcsweep{250}      
  \def\matterradius{2.35}      
  \def\paneloffset{8.0}
  \def\explodedistance{0.66}
  \def\centerdotradius{2.2pt}
  \def\regionlabeloffset{0.95}
  \def\regionlabely{-0.38}
  \def\measurementinnerradius{0.12} 
  \def\measurementticklength{0.20}

  \pgfmathsetmacro{\leftalpha}{(360-\leftarcsweep)/2}
  \pgfmathsetmacro{\rightalpha}{(360-\rightarcsweep)/2}
  \pgfmathsetmacro{\leftradius}{\matterhalfheight/sin(\leftalpha)}
  \pgfmathsetmacro{\rightradius}{\matterhalfheight/sin(\rightalpha)}
  \pgfmathsetmacro{\matteralpha}{asin(\matterhalfheight/\matterradius)}
  \pgfmathsetmacro{\leftcenterx}{-\leftradius*cos(\leftalpha)}
  \pgfmathsetmacro{\rightcenterx}{\rightradius*cos(\rightalpha)}
  \pgfmathsetmacro{\extraendangle}{180-\rightalpha}
  \pgfmathsetmacro{\topextraangle}{(90+\extraendangle)/2}
  \pgfmathsetmacro{\measurementtickinnerradius}{\rightradius+\measurementinnerradius}
  \pgfmathsetmacro{\measurementouterradius}{\measurementtickinnerradius+\measurementticklength}
  \pgfmathsetmacro{\measurementradius}{(\measurementtickinnerradius+\measurementouterradius)/2}

  \begin{scope}[rotate=90]
  \fill[region fill]
    (0,\matterhalfheight)
    arc[start angle=\leftalpha,
        delta angle=\leftarcsweep,
        radius={\leftradius cm}]
    -- cycle;
  \fill[region fill]
    (0,\matterhalfheight)
    arc[start angle={180-\rightalpha},
        delta angle={-\rightarcsweep},
        radius={\rightradius cm}]
    -- cycle;
  \draw[geometry arc]
    (0,\matterhalfheight)
    arc[start angle=\leftalpha,
        delta angle=\leftarcsweep,
        radius={\leftradius cm}];
  \draw[geometry arc]
    (0,\matterhalfheight)
    arc[start angle={180-\rightalpha},
        delta angle={-\rightarcsweep},
        radius={\rightradius cm}];
  \draw[arc measurement,black!60,<->,shorten <=3pt,shorten >=3pt]
    (\leftcenterx,0) -- node[pos=0.69,right=2pt] {$D_h$} (\rightcenterx,0);
  \draw[matter line]
    (0,-\matterhalfheight) -- (0,\matterhalfheight);
  \fill[black] (\leftcenterx,0) circle[radius=\centerdotradius];
  \fill[black] (\rightcenterx,0) circle[radius=\centerdotradius];
  \node at ({\leftcenterx-\regionlabeloffset},\regionlabely) {$E$};
  \node at ({\rightcenterx+\regionlabeloffset},\regionlabely) {$E$};
  \end{scope}

  \begin{scope}[shift={(\paneloffset,0)},rotate=90]
  \begin{scope}[shift={({-\explodedistance/2},0)}]
    \fill[region fill]
      (0,\matterhalfheight)
      arc[start angle=\leftalpha,
          delta angle=\leftarcsweep,
          radius={\leftradius cm}]
      arc[start angle={180+\matteralpha},
          delta angle={-2*\matteralpha},
          radius={\matterradius cm}]
      -- cycle;
    \draw[geometry arc]
      (0,\matterhalfheight)
      arc[start angle=\leftalpha,
          delta angle=\leftarcsweep,
          radius={\leftradius cm}];
    \draw[matter line]
      (0,\matterhalfheight)
      arc[start angle={180-\matteralpha},
          delta angle={2*\matteralpha},
          radius={\matterradius cm}];
    \fill[black] (\leftcenterx,0) circle[radius=\centerdotradius];
    \node at ({\leftcenterx-\regionlabeloffset},\regionlabely) {$E$};
  \end{scope}
  \begin{scope}[shift={({\explodedistance/2},0)}]
    \fill[region fill]
      (0,\matterhalfheight)
      arc[start angle={180-\rightalpha},
          delta angle={-\rightarcsweep},
          radius={\rightradius cm}]
      arc[start angle={-\matteralpha},
          delta angle={2*\matteralpha},
          radius={\matterradius cm}]
      -- cycle;
    \draw[dotted,line width=0.65pt,gray]
      (\rightcenterx,-\rightradius) --
      (\rightcenterx,\rightradius);
    \draw[geometry arc]
      (0,\matterhalfheight)
      arc[start angle={180-\rightalpha},
          delta angle={-\rightarcsweep},
          radius={\rightradius cm}];
    \draw[matter line]
      (0,\matterhalfheight)
      arc[start angle=\matteralpha,
          delta angle={-2*\matteralpha},
          radius={\matterradius cm}];

    \begin{scope}[shift={(\rightcenterx,0)}]
      \fill[black] (0,0) circle[radius=\centerdotradius];
      \node at (\regionlabeloffset,\regionlabely) {$E$};
      \draw[arc measurement,gray,dotted]
        (90:\measurementradius)
        arc[start angle=90,delta angle=-180,
            radius={\measurementradius cm}];
      \draw[arc measurement,gray,dotted]
        (90:\measurementradius)
        arc[start angle=90,delta angle={\extraendangle-90},
            radius={\measurementradius cm}];
      \foreach \tickangle in {90,-90,\extraendangle}
        \draw[arc measurement,gray]
          (\tickangle:\measurementtickinnerradius) --
          (\tickangle:\measurementouterradius);
      \node[gray,anchor=east] at ({180-\topextraangle-1}:\measurementouterradius+.2)
        {$\beta_E/2$};
      \node[gray,anchor=east] at (\topextraangle+1:\measurementouterradius+.2)
        {$\delta\beta/4$};
    \end{scope}
  \end{scope}

  \draw[<->,line width=0.55pt]
    ({-\explodedistance/2},0) --
    ({\explodedistance/2},0)
    node[midway,right=4pt] {glue};
  \end{scope}
  \node at ({\paneloffset/2-.35},0) {$=$};
\end{tikzpicture}%
}
\end{equation}
The geometry on the LHS is formed by gluing together the two mirror-image dilaton gravity black holes on the RHS. 

The gluing is specified by choosing curves in each of the two black hole geometries. These two curves are determined by the two junction conditions 
(see e.g.~\cite{BahChenMaldacena:2023})
\begin{equation}\label{junction}
 \partial_n\phi\big|^+_-
 =-2\pi m(\phi),
 \qquad
 K_+-K_-=-2\pi m'(\phi).
\end{equation}
For the $\mathbb{Z}_2$ symmetric case we are studying, the second equation is a consequence of the first one. For a unit-parametrized curve $(\tau(s),\phi(s))$ with $\frac{1}{f}\dot\phi^2 + f \dot\tau^2 = 1$, the equation becomes
\begin{equation}
\dot\tau_{\pm} = \mp \frac{\pi m(\phi)}{f(\phi)}.
\end{equation}
Substituting this into the unit-parametrization constraint, we also get
\begin{equation}
\dot\phi^2 = f(\phi) - \pi^2 m(\phi)^2.
\end{equation}
One can use these equations to compute $\delta\beta$ to first order in $m$, and one finds consistency with the general formula (\ref{deltabeta}), where now
\begin{equation}
 \langle \mathcal{O}\mathcal{O}\rangle_E =\exp\left[-2\int_{\phi_h}^{\infty}
 \frac{\d\phi\,m(\phi)}{\sqrt{f(\phi)}}
 +\text{counterterm}\right].
\end{equation}
It is also interesting to compute the distance $D_h$ between the two horizons,
shown as black dots in (\ref{gluingFig}).  Near either horizon,
\begin{equation}
 \phi-\phi_h=\frac{f'(\phi_h)}{4}\rho^2+O(\rho^4),
\end{equation}
where $\rho$ is a proper distance from the horizon. Taking the derivative at $\rho = D_h/2$, we find $
 \partial_n\phi|^+_-
 =-f'(\phi_h)D_h/2$, and therefore by (\ref{junction}) one finds that to first order in $m$
\begin{equation}\label{eqn:Dh}
 D_h=\frac{4\pi m(\phi_h)}{f'(\phi_h)}
 =\beta_E m(\phi_h).
\end{equation}

\subsection{Review: the double cone}
We will now discuss the second geometrical ingredient that will go into building the Saad wormhole. This is the double cone, which is a wormhole that contributes to the fixed-energy spectral form factor \cite{SaadShenkerStanford:2018,ChenIvoMaldacena:2024}.  To construct it, start with the Lorentzian two-sided black hole of energy $E$,
\begin{equation}\label{LorentzianBH}
 \d s^2=-f(\phi)\d t^2+\frac{\d\phi^2}{f(\phi)},
\end{equation}
and quotient by a Killing-time translation,
\begin{equation}
 t\sim t+T.
\end{equation}
Killing time runs in opposite directions on the two asymptotic boundaries, so their Lorentzian periodicities are $+T$ and $-T$.  The quotient therefore has two asymptotic boundaries and the topology of a cylinder. It can be drawn as two cones whose tips meet at the bifurcation surface:
\newsavebox{\doubleconedrawing}%
\sbox{\doubleconedrawing}{\adjustbox{margin=2pt}{%
\begin{tikzpicture}[
    region fill/.style={fill=black!7,draw=none},
    geometry line/.style={draw=black,line width=1.1pt,line cap=round},
    auxiliary line/.style={draw=gray,line width=0.65pt},
    horizon/.style={draw=gray,dashed,line width=0.6pt},
    first slice/.style={draw=red!70!black,line width=1.05pt},
    second slice/.style={draw=green!45!black,line width=1.05pt},
    singularity/.style={draw=black,line width=1.15pt,decorate,
      decoration={zigzag,segment length=3.2pt,amplitude=0.75pt}},
    flow arrow/.style={->,draw=gray,line width=0.7pt}
  ]
  \def\diagramhalfsize{1.40}
  \def\sliceheight{1.12}
  \def\singularitysag{0.34}
  \def\paneloffset{7.0}
  \def\conehalfwidth{2.05}
  \def\conehalfheight{1.18}
  \def\boundaryxradius{0.20}
  \def\horizondotradius{2.1pt}

  \fill[region fill]
    (-\diagramhalfsize,-\sliceheight) -- (0,0) --
    (-\diagramhalfsize,\sliceheight) -- cycle;
  \fill[region fill]
    (\diagramhalfsize,-\sliceheight) -- (0,0) --
    (\diagramhalfsize,\sliceheight) -- cycle;

  \draw[horizon]
    (-\diagramhalfsize,-\diagramhalfsize) --
    (\diagramhalfsize,\diagramhalfsize);
  \draw[horizon]
    (-\diagramhalfsize,\diagramhalfsize) --
    (\diagramhalfsize,-\diagramhalfsize);

  \draw[first slice]
    (-\diagramhalfsize,\sliceheight) --
    (\diagramhalfsize,-\sliceheight);
  \draw[second slice]
    (-\diagramhalfsize,-\sliceheight) --
    (\diagramhalfsize,\sliceheight);

  \draw[geometry line]
    (-\diagramhalfsize,-\diagramhalfsize) --
    (-\diagramhalfsize,\diagramhalfsize);
  \draw[geometry line]
    (\diagramhalfsize,-\diagramhalfsize) --
    (\diagramhalfsize,\diagramhalfsize);
  \draw[singularity]
    (-\diagramhalfsize,\diagramhalfsize)
    .. controls ({-0.55*\diagramhalfsize},{\diagramhalfsize-\singularitysag})
                and ({0.55*\diagramhalfsize},{\diagramhalfsize-\singularitysag})
    .. (\diagramhalfsize,\diagramhalfsize);
  \draw[singularity]
    (-\diagramhalfsize,-\diagramhalfsize)
    .. controls ({-0.55*\diagramhalfsize},{-\diagramhalfsize+\singularitysag})
                and ({0.55*\diagramhalfsize},{-\diagramhalfsize+\singularitysag})
    .. (\diagramhalfsize,-\diagramhalfsize);

  \node at ({\paneloffset/2-.3},0) {$\longrightarrow$};
  \node[above=3pt] at ({\paneloffset/2-.3},0) {identify};

  \begin{scope}[shift={(\paneloffset,0)}]
    \fill[region fill]
      (0,0) -- (-\conehalfwidth,\conehalfheight)
      arc[start angle=90,delta angle=180,
          x radius={-\boundaryxradius cm},
          y radius={\conehalfheight cm}] -- cycle;
    \fill[region fill]
      (0,0) -- (\conehalfwidth,\conehalfheight)
      arc[start angle=90,delta angle=-180,
          x radius={\boundaryxradius cm},
          y radius={\conehalfheight cm}] -- cycle;

    \draw[geometry line]
      (-\conehalfwidth,\conehalfheight) -- (0,0) --
      (\conehalfwidth,\conehalfheight);
    \draw[geometry line]
      (-\conehalfwidth,-\conehalfheight) -- (0,0) --
      (\conehalfwidth,-\conehalfheight);

    \draw[geometry line]
      (-\conehalfwidth,\conehalfheight)
      arc[start angle=90,delta angle=180,
          x radius={\boundaryxradius cm},
          y radius={\conehalfheight cm}];
    \draw[geometry line]
      (-\conehalfwidth,-\conehalfheight)
      arc[start angle=270,delta angle=180,
          x radius={\boundaryxradius cm},
          y radius={\conehalfheight cm}];
    \draw[geometry line]
      (\conehalfwidth,\conehalfheight)
      arc[start angle=90,delta angle=-180,
          x radius={\boundaryxradius cm},
          y radius={\conehalfheight cm}];
    \draw[geometry line,dotted, gray]
      (\conehalfwidth,-\conehalfheight)
      arc[start angle=270,delta angle=-180,
          x radius={\boundaryxradius cm},
          y radius={\conehalfheight cm}];

  \end{scope}
\end{tikzpicture}%
}}%
\begin{equation}\label{doubleConeFig}
 \adjustbox{valign=c}{\usebox{\doubleconedrawing}}
\end{equation}

Note that the quotient has a fixed point at the horizon, but the geometry can be made smooth by a small complex deformation of the radial contour.  In the near-horizon Rindler coordinate $\rho$, this prescription is
\begin{equation}
 \d s^2=-(\rho+\i\epsilon)^2\d t^2+\d\rho^2,
 \qquad t\sim t+T,
\end{equation}
up to a rescaling of $t$. Apart from this prescription near the tip, the geometry is the ordinary real Lorentzian black hole. The classical action of the double cone vanishes.  The contributions from the two exterior regions are equal and opposite, and the regulated tip gives no additional contribution. The geometry has a compact zero mode: one can shift the origin of Killing time on one boundary relative to the other by an amount $\Delta t$, with $\Delta t \sim \Delta t + T$. Integrating over this mode produces a factor of $T$, which is the gravitational origin of the ramp in the spectral form factor.

For the construction below, the important point is the following. The double cone gives a way to make a classical solution by gluing together two off-shell conical defects with deficit angles $2\pi(1\pm \i T/\beta_E)$, corresponding to horizons with purely Lorentzian periodicities $\pm T$.

\subsection{Combining the geometries}\label{sec:cutglue}
We now explain how to construct the Saad wormhole by combining the two previous constructions. The procedure is as follows:
\begin{enumerate}
\item Start with the backreacted two-point function geometry.
\item Introduce conical deficits $2\pi(1\pm \i T/\beta_E)$ at the two horizons, so the periodicity around these points is purely Lorentzian $\pm T$. At this stage the geometry is no longer a solution, because of the defects.
\item Join the two conical defect horizons together using a piece of the double cone. The geometry is now a solution again. In the RHS of the figure below, we sketch the resulting topology, with some cycles labeled $a,b,s$.
\end{enumerate}
\begin{equation}\label{SaadFig}
  \adjustbox{margin=1pt,valign=c}{%
\begin{tikzpicture}[
    region fill/.style={fill=black!7,draw=none},
    geometry arc/.style={draw=black,line width=1.1pt,line cap=round},
    matter line/.style={draw=red!70!black,line width=1.5pt,line cap=round},
    cycle line/.style={draw=gray,line width=0.8pt,line cap=round}
  ]
  \def\matterhalfheight{1.35}
  \def\arcsweep{250}
  \def\regionlabeloffset{0.95}
  \def\defectmarkhalfsize{2.2pt}
  \def\periodicityradius{0.30}
  \def\periodicitylabeloffset{0.40}
  \def\paneloffset{9.5}

  \pgfmathsetmacro{\alpha}{(360-\arcsweep)/2}
  \pgfmathsetmacro{\radius}{\matterhalfheight/sin(\alpha)}
  \pgfmathsetmacro{\centerx}{\radius*cos(\alpha)}

  \begin{scope}[rotate=90]
    \fill[region fill] (0,\matterhalfheight)
      arc[start angle=\alpha,delta angle=\arcsweep,
          radius={\radius cm}] -- cycle;
    \fill[region fill] (0,\matterhalfheight)
      arc[start angle={180-\alpha},delta angle={-\arcsweep},
          radius={\radius cm}] -- cycle;
    \draw[geometry arc] (0,\matterhalfheight)
      arc[start angle=\alpha,delta angle=\arcsweep,
          radius={\radius cm}];
    \draw[geometry arc] (0,\matterhalfheight)
      arc[start angle={180-\alpha},delta angle={-\arcsweep},
          radius={\radius cm}];
    \draw[matter line] (0,-\matterhalfheight) -- (0,\matterhalfheight);
    \node at ({-\centerx-\regionlabeloffset},0) {$E$};
    \node at ({\centerx+\regionlabeloffset},0) {$E$};
  \end{scope}

  \foreach \y/\periodicity in {\centerx/{+\mathrm{i}T},-\centerx/{-\mathrm{i}T}} {
    \begin{scope}[shift={(0,\y)}]
      \draw[black,line width=0.9pt,line cap=round]
        (-\defectmarkhalfsize,-\defectmarkhalfsize) --
        (\defectmarkhalfsize,\defectmarkhalfsize)
        (-\defectmarkhalfsize,\defectmarkhalfsize) --
        (\defectmarkhalfsize,-\defectmarkhalfsize);
      \draw[gray,line width=0.7pt,-{Stealth[length=3pt]}]
        (125:\periodicityradius)
        arc[start angle=125,delta angle=255,
            radius={\periodicityradius cm}];
      \node[right,inner sep=0pt] at (\periodicitylabeloffset,0)
        {$\periodicity$};
    \end{scope}
  }

  \node at ({\paneloffset/2},0) {\scalebox{1.5}[1]{$\longrightarrow$}};
  \node[above=3pt,align=center] at ({\paneloffset/2},0)
    {glue conical singularities\\with double cone};

  \begin{scope}[shift={(\paneloffset,0)}]
    \begin{scope}[rotate=90]
      \draw[geometry arc] (0,\matterhalfheight)
        arc[start angle=\alpha,delta angle=\arcsweep,
            radius={\radius cm}];
      \draw[geometry arc] (0,\matterhalfheight)
        arc[start angle={180-\alpha},delta angle={-\arcsweep},
            radius={\radius cm}];
    \end{scope}

    \draw[matter line] (-\matterhalfheight,0) -- (0.36,0)
      (0.94,0) -- (\matterhalfheight,0);

    \draw[cycle line,dash pattern=on 1.5pt off 1.5pt]
      (0.46,0.56)
      arc[start angle=180,delta angle=-180,x radius=0.20,y radius=0.085];
    \draw[cycle line]
      (0.46,0.56)
      arc[start angle=180,delta angle=180,x radius=0.20,y radius=0.085];

    \draw[geometry arc]
      (-0.08,1.90)
      .. controls (-0.08,1.48) and (0.86,1.40) .. (0.86,0.50)
      .. controls (0.96,-0.38) and (0.88,-1.12) .. (0.46,-1.52)
      .. controls (0.24,-1.72) and (-0.08,-1.76) .. (-0.08,-1.90);
    \draw[geometry arc]
      (-0.10,1.10)
      .. controls (0.28,1.42) and (0.50,0.76) .. (0.50,0)
      .. controls (0.50,-0.76) and (0.28,-1.42) .. (-0.10,-1.10);

    \draw[cycle line]
      (-1.10,0)
      .. controls (-1.10,0.55) and (-1.48,1.47) .. (-0.88,1.93)
      .. controls (-0.63,2.125) and (-0.32,2.23) .. (0,2.23)
      .. controls (0.32,2.23) and (0.63,2.125) .. (0.88,1.93)
      .. controls (1.48,1.47) and (1.10,0.55) .. (1.10,0)
      .. controls (1.10,-0.55) and (1.48,-1.47) .. (0.88,-1.93)
      .. controls (0.63,-2.125) and (0.32,-2.23) .. (0,-2.23)
      .. controls (-0.32,-2.23) and (-0.63,-2.125) .. (-0.88,-1.93)
      .. controls (-1.48,-1.47) and (-1.10,-0.55) .. (-1.10,0)
      -- cycle;

    \draw[cycle line] (0.05,0) ellipse[x radius=0.65,y radius=1.45];

    \node[gray,anchor=east,inner sep=0pt] at (0.39,0.43) {$a$};
    \node[gray] at (-0.73,-1.80) {$b$};
    \node[gray] at (-0.69,0.72) {$s$};
  \end{scope}
\end{tikzpicture}%
}
\end{equation}

Let $\beta_1$ and $\beta_2$ be the lengths of the boundaries of the black hole geometries that are glued together. In the microcanonical ensemble, these lengths are not fixed, but have to be determined in order that the energy should be $E$. In the original backreacted two-point function geometry, we have $\beta_1 = \beta_2 = (\beta_E + \delta\beta)/2$. However, after step 2 of the above construction, we have
\begin{align}
\beta_1 = \frac{\beta_E + \delta\beta}{2}  - \left(\beta_E + \i T\right) = \frac{\delta\beta - \beta_E}{2} - \i T\\
\beta_2 = \frac{\beta_E + \delta\beta}{2}  - \left(\beta_E - \i T\right) = \frac{\delta\beta - \beta_E}{2} + \i T.
\end{align}
In particular, $\beta_1,\beta_2$ have equal negative Euclidean parts, and opposite Lorentzian parts. This is the appropriate boundary condition for a microcanonical two-sided correlation function with Lorentzian time $T$.

The (microcanonical ensemble) action of the resulting solution is
\begin{align}\label{eqn:classicalaction}
-I &= -I_{\text{2pt}} - 2S(E) \\ &\approx S(E) + \log\langle \mathcal{O}\mathcal{O}\rangle_E - 2S(E) \\ &= -S(E) + \log\langle \mathcal{O}\mathcal{O}\rangle_E.
\end{align}
Crucially, this action is independent of $T$, so this wormhole gives a non-decaying contribution to the two point function. Note that in step three, one can insert a twist in the double cone gluing. This twist gives a factor proportional to $a\propto T$, so the final answer will be proportional to $T e^{-S_E}$. Normalizing by the disk partition function, this would be $T e^{-2S_E}$.

In fact, one can be more precise about the overall numerical coefficient. Parametrize the twist by $T_{\rm rel}$, where $0 \le T_{\rm rel} < T$. In the double cone, the combined phase space measure for the overall energy and $T_{\rm rel}$ is $\frac{\d E\d T_{\rm rel}}{2\pi}$ \cite{ChenIvoMaldacena:2024}. In an ensemble where the average of the two boundary energies is fixed, we will only integrate over $T_{\rm rel}$, and we expect
\begin{equation}
\tr_E[O(T) O(0)]  \supset e^{-S_E}\langle \mathcal{O}\mathcal{O}\rangle_E \times \frac{T}{2\pi}.
\end{equation}
On the LHS, the trace is computed with a fixed average of the two energies. This formula can be justified as follows \cite{Saad:2019pqd}. In pure dilaton gravity, the Hilbert space of an interval has a single state for each energy, so the computation factorizes (ignoring the mapping class group, see \cite{Saad:2019pqd}):
\newcommand{\HandleDiskCuts}[1]{%
\begin{tikzpicture}[
  scale=.68, line cap=round,
  boundary/.style={draw=black,line width=.85pt},
  cut/.style={draw=black!65,line width=.63pt,dash pattern=on 2.4pt off 1.45pt}
]
  \def\cutgap{#1}
  \def\matterhalfheight{1.35}
  \def\arcsweep{250}
  \pgfmathsetmacro{\alpha}{(360-\arcsweep)/2}
  \pgfmathsetmacro{\radius}{\matterhalfheight/sin(\alpha)}
  \begin{scope}[yshift={-\cutgap cm},rotate=90]
    \draw[boundary] (0,\matterhalfheight)
      arc[start angle=\alpha,delta angle=\arcsweep,radius={\radius cm}];
  \end{scope}
  \begin{scope}[yshift={\cutgap cm},rotate=90]
    \draw[boundary] (0,\matterhalfheight)
      arc[start angle={180-\alpha},delta angle={-\arcsweep},radius={\radius cm}];
  \end{scope}

  \ifdim\cutgap pt>0pt
    \def\cutbank{(-\matterhalfheight,0)
      .. controls (-.75,1.17) and (.75,1.17) .. (\matterhalfheight,0)}
    \foreach \side in {1,-1} {
      \begin{scope}[yscale=\side]
        \draw[cut] \cutbank;
        \draw[cut,yshift={\cutgap cm}] \cutbank;
      \end{scope}
    }
  \fi

  \draw[red!70!black,line width=1.1pt]
    (-\matterhalfheight,0) -- (\matterhalfheight,0);

  \def\outerhandle{(-.08,1.90)
    .. controls (-.08,1.48) and (.86,1.40) .. (.86,.50)
    .. controls (.96,-.38) and (.88,-1.12) .. (.46,-1.52)
    .. controls (.24,-1.72) and (-.08,-1.76) .. (-.08,-1.90)}
  \def\innerhandle{(-.10,-1.10)
    .. controls (.28,-1.42) and (.50,-.76) .. (.50,0)
    .. controls (.50,.76) and (.28,1.42) .. (-.10,1.10)}
  \begin{scope}[yscale={1+\cutgap/1.5}]
    \fill[white] \outerhandle -- \innerhandle -- cycle;
    \draw[boundary] \outerhandle;
    \draw[boundary] \innerhandle;
  \end{scope}

  \node at (-.67,{1.52+\cutgap}) {$E_1$};
  \node at (-.67,{-1.52-\cutgap}) {$E_2$};
  \ifdim\cutgap pt>0pt
    \node at (-.28,.44) {$E_1$};
    \node at (-.28,-.44) {$E_2$};
  \fi
\end{tikzpicture}%
}%
\begin{equation}
\adjustbox{margin=1pt,valign=c}{%
\HandleDiskCuts{0}%
}
= \adjustbox{margin=1pt,valign=c}{%
\HandleDiskCuts{.34}%
}
= \langle \rho(E_1)\rho(E_2)\rangle_{\text{cyl}}|\mathcal{O}_{E_1,E_2}|_{\rm disk}^2.
\end{equation}

\subsection{Corrections from matter loops in JT gravity}\label{sec:one-loop}
In this section, we will study the effect of matter loops by estimating the partition function of a free matter field on this classical solution. Note that because of the negative Euclidean time evolution, the on-shell handle disk violates the Kontsevich-Segal-Witten criterion \cite{Kontsevich:2021dmb,Witten:2021nzp}. However, we will find that for large time $T$, matter fluctuations are nevertheless suppressed (as in \cite{BahChenMaldacena:2023}) and we will later interpret their effect in terms of small corrections to ETH and RMT.

On the handle disk, there are three basic cycles that matter loops can wind around. These are labeled $a,b,s$ in figure (\ref{SaadFig}). All cycles on the handle disk are compositions of the $a,s$ cycles. In JT gravity, a loop of matter winding around a cycle of length $\ell$ is suppressed by $e^{-\ell\Delta}$ where $\Delta$ is the conformal dimension of the matter field -- so the effect of matter loops will be small if all of the cycles are long. In JT gravity, cycle lengths can be computed using
\begin{equation}\label{eqn:elltr}
\cosh\left(\frac{\ell}{2}\right) = \frac{1}{2}\tr\, U_\ell
\end{equation}
where $U_\ell$ is the SL$(2,\mathbb{R})$ holonomy associated to the cycle. Or, in other words, it is the covering space isometry that generates the identification corresponding to that cycle. To compute the holonomies, we will use the following basis for the isometries of AdS$_2$:
\begin{equation}
K=\text{boost} = \frac{\i}{2}\sigma_1,~~~H=\text{global time evolution}= \frac{1}{2}\sigma _2,~~~P=\text{translation} = \frac{\i}{2}\sigma_3.
\end{equation}

In discussing matter loops, a useful reference timescale is the {\it Thouless time}, defined as the decay time associated to the slowest-decaying quasinormal mode:
\begin{equation}
T_{\rm Thouless} \equiv \frac{1}{\min_{\omega \in QNM}\text{Im}(-\omega)}.
\end{equation}
For black holes in higher dimensions, this definition and some of the discussion below would need to be modified due to the existence of long-lived orbiting excitations of the black hole, see \cite{ChenIvoMaldacena:2024} for comments in the context of the double cone.

\subsubsection{The \texorpdfstring{$a$}{a} cycle}
We will start with the $a$ cycle, which goes around one of the conical deficits, or equivalently it goes around the periodic direction of the double cone part of the geometry. In JT gravity, the double cone is formed by an identification by boost, and the length of the geodesic in this topological class is 
\begin{align}
\cosh\left(\frac{a}{2}\right) &= \frac{1}{2}\tr\left( e^{-\i K \frac{2\pi}{\beta_E}T}\right) = \cosh\left(\frac{\pi T}{\beta_E}\right).
\end{align}
In particular, we see that the length is simply proportional to $T$, and for $T \gg T_{\rm Thouless}$ the effect of matter loops on the $a$ cycle will be suppressed.

\subsubsection{The \texorpdfstring{$s$}{s} cycle} 
The $s$ cycle threads the handle provided by the double cone wormhole, intersecting $\mathcal{O}$  once. In JT gravity, the SL$(2,\mathbb{R})$ holonomy is a product of the translation between the two defects, and the twist around either one, leading to the length
\begin{align}
\cosh\left(\frac{s}{2}\right) &= \frac{1}{2}\tr\left(e^{-\i K \frac{2\pi}{\beta_E}T_{\rm rel}}e^{-D_h H}\right) \\ &= \cosh\left(\frac{D_h}{2}\right)\cosh\left(\frac{\pi T_{\rm rel}}{\beta_E}\right).
\end{align}
Here $0 < T_{\rm rel} < T$ is the relative time translation inserted in the gluing of the two defects into the double cone. In our context, $D_h$ will be small, so the formula approximately reduces to the statement that the length is proportional to $T_{\rm rel}$. The corresponding matter loops will be suppressed if the twist $T_{\rm rel}$ is larger than the Thouless time. For large $T$, this will be true for most of the integration range $0 < T_{\rm rel} < T$. However, close to the endpoints the $s$ cycle will be short and the low energy description breaks down. We will come back to this below.

\subsubsection{The \texorpdfstring{$b$}{b} cycle}
The $b$ cycle is homologous to the asymptotic boundary, intersecting $\mathcal{O}$ twice. This cycle is also long if $T$ is sufficiently large, although as we will see the criterion depends on the mass of the field dual to $\mathcal{O}$. In JT gravity, there is a unique geodesic in this topological class, with length
\begin{align}
\cosh\left(\frac{b}{2}\right) &= \frac{1}{2}\tr\left(e^{-D_h H} e^{\i K \frac{2\pi}{\beta_E}T+\pi K} e^{-D_h H} e^{-\i K \frac{2\pi}{\beta_E}T+\pi K}\right) \\ &= 2\sinh^2\left(\frac{D_h}{2}\right)\sinh^2\left(\frac{\pi T}{\beta_E}\right) - 1.
\end{align}
This is an interesting formula because the scambling effect of nonzero $D_h$ is essential for making the length long for large $T$. In particular, matter loops along the $b$ cycle are suppressed for $T \gg 2t_\mathcal{O} + T_{\rm Thouless}$ where $t_\mathcal{O}$ is the scrambling time associated to $\mathcal{O}$. 

\subsubsection{Other cycles}
 One can build other cycles on the handle disk by combining $a$ and $s$ cycles. These cycles are generically long, but can become short near certain rational values of $T_{\rm rel}/T.$\footnote{This was pointed out to us by AI \cite{AI} during proofreading.} Among them, the slowest decaying is a cycle $c = a^{-1} s^2$.
Its length is given by:
\begin{align}
\cosh\left(\frac{c}{2}\right) &= \frac{1}{2}\tr\left(e^{-\i K \frac{2\pi}{\beta_E}(T_{\rm rel}-T)}e^{-D_h H} e^{-\i K \frac{2\pi}{\beta_E}T_{\rm rel}} e^{-D_h H}\right) \\ 
&=\cosh^2\frac{D_h}{2}
\cosh\left[\frac{2\pi}{\beta_E}
\left(T_{\rm rel}-\frac T2\right)\right]+\sinh^2\frac{D_h}{2}
\cosh\frac{\pi T}{\beta_E}.
\end{align}
This is minimized at $T_{\rm rel}=T/2$, where the net boost evolution vanishes. However, as in the case of the $b$ cycle, the scrambling effect associated to $D_h$ leads to an imperfect cancellation between forwards and backwards boost operators, represented by the second term on the RHS. This term ensures that the cycle is long provided $T\gg 4 t_{\mathcal{O}}+T_{\rm Thouless}$.

\subsection{Corrections from matter loops beyond JT gravity}
We will now make some comments on the effect of matter loops beyond JT gravity. As a first step, it is helpful to reconsider JT results in a slightly more precise way. Suppose that a single cycle on the geometry becomes small. In JT gravity, the partition function of matter loops wrapping this cycle is
\be
Z_{\text{QFT}}(\ell)=\Tr_{\mathcal{H}_{\text{QFT}}}(U_{\ell}),
\ee
where $\mathcal{H}_{\text{QFT}}$ denotes the semiclassical matter Hilbert space living on the TFD state, $\ell$ labels the corresponding cycle, and $U_{\ell}$ denotes the representation of the corresponding SL(2,R) operator on $\mathcal{H}_{\text{QFT}}$. In other words,  $Z_{\text{QFT}}(\ell)$ 
is the matter partition function on the double trumpet with closed geodesic $\ell$. If $\ell$ is large and the matter excitations are suppressed, $Z_{\text{QFT}}(\ell)$ will be close to one.
For the $a,s,b$ cycles, we have:
\be
U_a=e^{-\i K \frac{2\pi}{\beta_E}T},~~~U_s=e^{-\i K \frac{2\pi}{\beta_E}T_{\rm rel}}e^{-D_h H},~~~U_b=e^{-D_h H} e^{\i K \frac{2\pi}{\beta_E}T+\pi K} e^{-D_h H} e^{-\i K \frac{2\pi}{\beta_E}T+\pi K}.
\ee
Remember that $H$ generates the global time translation and the operator $e^{-D_h H}$ comes from the backreaction of the external operator $\mathcal{O}$ whose main effect is to separate a small distance $D_h$ between the two horizons. Away from JT gravity, it is not an exact isometry, but acts as an approximate symmetry in the near horizon region  \cite{ChenIvoMaldacena:2024} generated by the shockwave modes $P^{\pm}$. More precisely, we have $H=P^++P^-$ where:
\be
[K,P^{\pm}]=\pm \i P^{\pm}.
\ee
At late time and small $D_h$, we will replace:
\be\label{willreplace:label}
\Tr (U_s)\approx \Tr(e^{-\i \tilde K \frac{2\pi}{\beta_E}T_{\rm rel}}),~~~\Tr(U_b)\approx \Tr (e^{-D_h P^+} e^{\i K \frac{2\pi}{\beta_E}T+\pi K} e^{-D_h P^-} e^{-\i K \frac{2\pi}{\beta_E}T+\pi K}).
\ee
Here $\tilde K$ is the modified boost operator \cite{ChenIvoMaldacena:2024} while $K$ is the unmodified boost operator.

This is now in a form that can be analyzed beyond the JT approximation. In particular, it was shown in \cite{ChenIvoMaldacena:2024} that the eigenvalues of the modified boost operator are the quasinormal modes, so for the $a$ and $s$ cycles we have simply
\begin{align}
Z_{\text{QFT}}(a)&=1 + \sum_{\omega\in \rm{QNM}} e^{-\i \omega T} + \dots\\
Z_{\rm QFT}(s)&\approx 1 + \sum_{\omega\in \rm{QNM}} e^{-\i \omega T_{\rm rel}} + \dots
\end{align}
Here the ``1'' comes from the contribution of the vacuum, the sum is for the single particle states, and the dots are multi-particle states. 

The $b$ cycle requres some further analysis, and we show in Appendix \ref{sec:ETHoneloop} that the type of trace on the right in (\ref{willreplace:label}) becomes a sum over a pair of quasinormal modes:
\be\label{eqn:latetimebcycle}
Z_{\text{QFT}}(b)\approx  1+ \sum_{\omega,\omega'\in\rm{QNM}} c_{\omega,\omega'} e^{\i (\omega')^*(T-2 t_{\mathcal{O}}-\i \beta_E/2)}\times e^{-\i \omega(T-2 t_{\mathcal{O}}+\i \beta_E/2)} + \dots.
\ee
Recall that quasinormal modes have negative imaginary parts, so both of the factors involving $\omega$ and $(\omega')^*$ will decay for large positive $T$, and particle excitations around the $b$ cycle will be suppressed for $T \gg 2t_{\mathcal{O}} + T_{\rm Thouless}$.\footnote{However, an interesting feature here is that because of the imaginary evolution by $\i\beta_E/2$, the real part of $\omega$ can lead to enhancement, as in \cite{BahChenMaldacena:2023}. For sufficiently large $T$, the suppresion will win, but see comments in \cite{BahChenMaldacena:2023} that would be relevant for higher dimensional black holes where one can have large $\omega_R$ and small $\omega_I$ associated to orbits with large angular momentum.} Finally, for the $c$ cycle, a similar analysis leads to
\be\label{eqn:latetimeccycle}
Z_{\text{QFT}}(c)\approx  1+ \sum_{\omega,\omega'\in\rm{QNM}} c_{\omega,\omega'} e^{\i (\omega')^*(T-T_{\rm rel} -2 t_{\mathcal{O}})}\times e^{-\i \omega(T_{\rm rel}-2 t_{\mathcal{O}})} + \dots.
\ee
Excitations along the $c$ cycle will be suppressed for any value of $T_{\rm rel}$ if $T\gg 4t_{\mathcal{O}} + T_{\rm Thouless}$.

\subsection{Higher dimensions}
In constructing these solutions, we used a special property of dilaton gravity (or more generally of gravity with spherical symmetry) that away from the matter insertion, the solution is just an unperturbed black hole. In higher dimensions with localized matter, this will not be true, and the solution will be more complicated. However, if $m$ is the mass of the $\mathcal{O}$ particle, we expect that it will be possible to construct a solution in an approximation where $G m \to 0$ so backreaction can be ignored for most purposes, but $G m e^{T/2}$ is fixed or large, so the the shockwave modes create enough separation between the horizons. It would be interesting to study this further.

\clearpage
\section{Time scales for the onset of random matrix universality}\label{sec:time-scales}
The basic conclusion of the discussion of matter loops is that 
\begin{equation}\label{eqn:Saad2pt}
\Tr_E\!\left(\mathcal{O}(T)\mathcal{O}(0)\right)
\supset
e^{-S_E}\langle \mathcal{O}\mathcal{O}\rangle_E
\times
\frac{T}{2\pi},
\qquad
T \gg 4t_{\mathcal{O}} + T_{\text{Thouless}}.
\end{equation}
The condition $T \gg 4t_{\mathcal{O}} + T_{\text{Thouless}}$  ensures that matter excitations along the $c$ cycle are suppressed. We have assumed $t_{\mathcal{O}}\gg T_{\text{Thouless}}$ so that there is a parametrically large separation between the time scale of the Saad wormhole and the double cone, and this also ensures the existence of a large moduli space where particles around the $s$ cycle are suppressed. The small twist region leads to a non-universal constant correction to the late time two point function.

We now interpret this result and some of its correcions in the boundary theory. For simplicity, we assume the existence of an ensemble of boundary theories, which allows us to separate connected and disconnected contributions. The existence of separation between the various time scales approaching random matrix universality has already been noticed in \cite{Dymarsky:2018ccu, Wang:2021mtp, Altland:2021rqn} from various other perspectives. 

We first consider the universal late time contribution. From the boundary point of view, this can be explained as a consequence of ETH combined with random matrix universality (RMU)\cite{Saad:2019pqd}:  
\begin{itemize}
\item ETH is an ansatz stating that, in a chaotic quantum many-body system, the matrix elements of a simple operator $\mathcal{O}$ in the energy eigenbasis should depend smoothly on the energies:
\begin{equation}
\text{ETH}: \qquad \langle E_m|\mathcal{O}|E_n\rangle
    =
    f_{\mathcal{O}}(\bar E)\delta_{mn}
    +e^{-S(\bar E)/2}g_{\mathcal{O}}(\bar E,\omega)R^{\mathcal{O}}_{mn},\quad \bar E={E_n+E_m\over 2},~~~\omega=E_m-E_n.
    \end{equation}
Here $f,g$ are smooth functions of the energies $E_n$ and $E_m$, and the off-diagonal matrix $ R^{\mathcal{O}}_{mn}$ is an erratic, independent Gaussian\footnote{Here by ETH, we mean the standard gaussian ETH ansatz \cite{Deutsch1991, Srednicki1994, srednicki1999approach}. On the other hand, one can also define generalized ETH by including non-gaussian correction to captures higher point correlations \cite{Foini:2018sdb,Jafferis:2022uhu,Jafferis:2022wez, Pappalardi:2022aaz, deBoer:2024mqg, Abdalla:2026epp}.} amplitude with variance one:
\be
\overline{R^{\mathcal{O}}_{mn}}=0,
    \qquad
    \overline{|R^{\mathcal{O}}_{mn}|^2}=1,
    \qquad
    R^{\mathcal{O}}_{mn}=(R^{\mathcal{O}}_{nm})^*.
\ee
\item RMU asserts that, when the energy difference is smaller than the Thouless energy $E_{\text{Thouless}}$, the spectral correlator should display random matrix behavior. For a GUE system, we have:
\be
\text{RMU}:\qquad \overline{  \rho(E)\rho(E')}|_c
    \supset
    -\frac{\sin^2\!\bigl(\pi (E-E')\rho(E)\bigr)}
      {\pi^2(E-E')^2}
    \sim
    -\frac{1}{2\pi^2(E-E')^2}+\cdots .
\ee
\end{itemize}
Assuming ETH and no correlations between the amplitude $R^{\mathcal{O}}_{mn}$ and energy eigenvalues $E_n$, the microcanonical two-point function can be approximated as follows:\footnote{We assume the  smooth one-point function of $\mathcal{O}$ vanishes, namely $f_{\mathcal{O}}=0$.}
\begin{equation}\label{eqn:2ptspectraldecom}
\Tr_E\!\left(\mathcal{O}(T)\mathcal{O}(0)\right)\equiv \sum_{E_m\sim E_n\sim E} e^{\i (E_m-E_n)T} |\langle E_m|\mathcal{O}|E_n\rangle|^2
\approx \int \d \omega e^{\i \omega T} \rho(E+{\omega\over 2}) \rho(E-{\omega\over 2})  e^{-S(E)} g_{\mathcal{O}}(E,\omega)^2.
\end{equation}
Treating $\rho$ as a random variable then gives two terms, corresponding to the connected and disconnected contributions to the $\rho \rho$ correlator.
For the disconnected contribution, we use the smooth approximation $\rho(E)=e^{S(E)}$, which leads to the early-time correlator $G_{\mathcal{O}}(T)$ whose quasinormal-mode decay is controlled by $g_{\mathcal{O}}(E,\omega)$:
\be
e^{S(E)} G_{\mathcal{O},E}(T)= e^{S(E)} \int \d\omega e^{\i \omega T} g_{\mathcal{O}}(E,\omega)^2.
\ee
This is the microcanonical two-point function on the disk. Fourier transformation gives:
\be
\langle \mathcal{OO}\rangle_E=\int {\d T\over 2\pi} G_{\mathcal{O},E}(T)=g_{\mathcal{O}}(E,0)^2.
\ee
The connected correlation from RMU $\rho(E+{\omega\over 2}) \rho(E-{\omega\over 2}) \supset -{1\over 2\pi^2 \omega^2}$ contributes to a universal ramp contribution that is non-perturbatively suppressed:
\be
\Tr_E\!\left(\mathcal{O}(T)\mathcal{O}(0)\right)\supset e^{-S(E)}\int \d\omega e^{\i \omega T} g_{\mathcal{O}}(E,\omega)^2 \times {-1\over 2\pi^2 \omega^2}=e^{-S(E)}\int {\d t\over 2\pi} {|T-t|\over 2\pi} G_{\mathcal{O},E}(t). 
\ee
When $T$ is much greater than the decay time of $G_{\mathcal{O},E}(t)$, and $\mathcal{O}$ is sufficiently heavy for the $t$ integral to admit a saddle-point approximation, we recover \eqref{eqn:Saad2pt}.

\subsection{Matter corrections}

We now discuss the time scales for approaching this universal regime. It is useful to compare the Saad wormhole with the double cone and ETH wormhole (see Table \ref{tab:wormhole-comparison}).\\
\\

\renewcommand{\arraystretch}{1.4}
\setlength{\tabcolsep}{4pt}
\begin{lrbox}{\wormholetablebox}%
\begin{tabular}{|c|c|c|c|c|}
\hline
Observable & Wormhole & Time scale & late time result & Sketch \\
\hline
$\left|\operatorname{Tr}_E e^{-\mathrm{i}HT}\right|^2$ & Double cone & $T_{\text{Thouless}}$ & $\dfrac{T}{2\pi}$
 & \rule[-.8cm]{0pt}{1.6cm}\DoubleCone \\
\hline
$\left|\operatorname{Tr}_E V(T)W(0)\right|^2$ & ETH wormhole & $T_{\text{Thouless}}+t_V+t_W$
 & $\langle VV\rangle_E\langle WW\rangle_E$
 & \rule[-.8cm]{0pt}{1.6cm}\ETHWormhole \\
\hline
$\operatorname{Tr}_E\!\left(\mathcal O(T)\mathcal O(0)\right)$ & Saad wormhole & $T_{\text{Thouless}}+4t_{\mathcal O}$
 & $e^{-S(E)}\langle\mathcal{OO}\rangle_E\dfrac{T}{2\pi}$
 & \rule[-.8cm]{0pt}{1.6cm}\SaadWormhole \\
\hline
\end{tabular}
\end{lrbox}%
\begin{minipage}{\wd\wormholetablebox}
\centering
\usebox{\wormholetablebox}
\captionsetup{font=small,justification=justified,singlelinecheck=false,skip=10pt}
\captionof{table}{Time scales and late time results for the double cone, ETH wormhole, and Saad wormhole.}
\label{tab:wormhole-comparison}
\end{minipage}
\\
\\

The double cone computes the SFF, which directly probes the spectral correlator $\rho\rho$. The matter loop on the double cone exhibits quasinormal-mode decay, $e^{-\i \omega_{\text{QNM}} T}$. Requiring these contributions to decay defines the Thouless time $T_{\text{Thouless}}$ and the Thouless energy $E_{\text{Thouless}}$.\\

The ETH wormhole gives a non-perturbative correction to the squared two-point function $\left|\operatorname{Tr}_E V(T)W(0)\right|^2$. The matter loop on the ETH wormhole exhibits both quasinormal-mode and anti-quasinormal-mode decay, with an effective decay time $T-t_V-t_W$; see \eqref{eqn:ETHQNM}. Here, $t_{V,W}$ are the scrambling times associated with the operators $V,W$. For $T\gg T_{\text{Thouless}}+t_V+t_W$,\footnote{Notice that this is also the timescale for decorrelation between the left and right boundaries in the two-shock wormhole geometry \cite{Shenker:2013yza}, when the shocks are separated by this time interval.}
the ETH wormhole contribution approaches the universal late time result $\langle VV\rangle_E\langle WW\rangle_E$. This late time value can be understood from ETH by assuming that the matrix elements of $V$ and $W$ are uncorrelated:
\be
\overline{R^{W}_{mn} R^{V}_{nm} R^{W}_{kl} R^V_{lk}}
=
\overline{R^{W}_{mn} R^{W}_{kl}}
\times
\overline{R^{V}_{nm} R^V_{lk}}
=
\delta_{ml}\delta_{nk}.
\ee
However, this condition cannot hold for all matrix elements: for example, the simple operators $V$ and $W$ should commute.\footnote{The matter-loop correction to the ETH wormhole accounts for the off-diagonal corrections involving these matrix elements \cite{Jafferis:2022uhu,Jafferis:2022wez}, which can be expressed in terms of the bulk trace in \eqref{eqn:ETHtrace}:
\begin{align}
& \overline{\sum_{m,n,k,l}
\delta(E_1-E_m)\delta(E_2-E_n)
\delta(E_3-E_k)\delta(E_4-E_l)
R^{W}_{mn} R^{V}_{nm} R^{W}_{kl} R^V_{lk}}
\\
& \supset
\rho\left(\frac{E_1+E_4}{2}\right)
\rho\left(\frac{E_2+E_3}{2}\right)
\tr_{\mathcal{H}_{\text{QFT}}}
\left(
\delta(K-E_{14}) e^{-D_W H}
\delta(K-E_{23}) e^{-D_V H}
\right).
\end{align}
Here, $K,H$ are the near-horizon generators in \eqref{eqn:Poincare}, and $D_{V,W}$ are the distances defined in \eqref{eqn:Dh}.}
After scrambling, one expects local operators to approximate Haar-random operators. This is consistent with the appearance of the two scrambling times threshold $t_{V,W}$ in the ETH wormhole.\\

The Saad wormhole probes the statistics of the matrix elements and the energy eigenvalues through the combination
\be\label{eqn:rhorhoRR}
\overline{\sum_{m,n}
\delta(E_1-E_m)\delta(E_2-E_n)
|R^{\mathcal{O}}_{mn}|^2}.
\ee
As shown above, if we assume statistical independence between the random amplitude $R^{\mathcal{O}}_{mn}$ and the energy eigenvalues, then this sum reduces to the spectral correlator:
\be
\sum_{m,n}
\overline{\delta(E_1-E_m)\delta(E_2-E_n)}
\times
\overline{|R^{\mathcal{O}}_{mn}|^2}
=
\overline{\rho(E_1)\rho(E_2)}.
\ee
This explains the late time universal contribution of the Saad wormhole. The non-universal correction to the Saad wormhole therefore predicts deviations from the preceding assumptions. There are four possible types of corrections:
\begin{itemize}
\item The connected correlator $\overline{\rho\rho}|_c$ can deviate from the random-matrix result, as in the double cone. This leads to a multiplicative correction to the ramp.
\item The square of the diagonal matrix element can contain $e^{-2S(E)}$ correlations, this leads to a time independent correction:
\be\label{eqn:diagonalcorr}
\sum_{E_n\sim E} \overline{|\langle E_n |\mathcal{O}|E_n\rangle|^2}= e^{-S(E)}\#.
\ee
\item  The off-diagonal matrix elements can have non-perturbative correction 
\be\label{eqn:ETHoffdiag}
  \overline{|R^{\mathcal{O}}_{mn}|^2}=1+ e^{-2S(E)} h_{\mathcal{O}}(E,\omega)+....
\ee
Alternatively, one can think of it as $e^{-2S(E)}$ corrections to $g_{\mathcal{O}}^2$ in \eqref{eqn:2ptspectraldecom}, where $\rho(E)$ still takes the smooth approximation. Such corrections should decay in time.
\item There can be correlations between $|R^{\mathcal{O}}_{mn}|^2$ and $\delta(E_1-E_m)\delta(E_2-E_n)$. From the boundary perspective, those types of corrections are not very intuitive.
\end{itemize}
We propose that the bulk duals of these  types of corrections are loops wrapping the $a$, $s$, $c$-type and $b$ cycles, respectively. 

\begin{itemize}
\item The most direct correspondence is between $a$-cycle loops and corrections to the connected correlator $\overline{\rho\rho}|_c$. These are of the same type as the corrections on the double cone.

\item Since the local geometry around the $s$-cycle is the same as the one point function square wormhole, it is natural to identify their the matter corrections with statistics of the one point function. Moreover, we see that those corrections are time independent, consistent with \eqref{eqn:diagonalcorr}.

\item We propose that $b$-cycle loops correspond to the non-Gaussian corrections in \eqref{eqn:rhorhoRR}. Since a particle wrapping a $b$ cycle allows an energy difference between the asymptotic boundary and the black hole interior:
\begin{equation}
\begin{tikzpicture}[scale=0.9,
    baseline={([yshift=-0.15cm]current bounding box.center)},
    line width=1pt,line cap=round
]
    \draw[fill=gray!15] (0,0) circle (2);

    \draw[fill=white] (0,.65) circle (.4);
    \draw[fill=white] (0,-.65) circle (.4);
    \draw[-{Stealth[length=4pt,width=4pt]}] (0,1.05)
        arc[start angle=90,end angle=0,radius=.4];
    \draw[-{Stealth[length=4pt,width=4pt]}] (0,-1.05)
        arc[start angle=-90,end angle=0,radius=.4];
   \node at (0.7,-.65) {$E_4$};

    \draw[draw=red!70!black,line width=1pt] (2,0) -- (-2,0);

    \draw[draw=gray,line width=0.8pt] (0,0) circle (1.45);
     \node[gray,inner sep=0pt] at (-1,.72)
        {$b$};
    \node[inner sep=0pt] at (1.6,.72)
        {$E_1$};
        \node[outer sep=0pt] at (0.7,.72)
        {$E_3$};
           \node at (1.6,-.65) {$E_2$};
            \node at (2.4,0) {$\mathcal{O}$};
            \node at (-2.4,0) {$\mathcal{O}$};
\end{tikzpicture}
\end{equation}
We interpret the non-Gaussian correction as introducing a spectral correlator evaluated at different energies through dressing with the winding particle:
\be\label{eqn:b-corr}
\overline{\sum_{m,n}
\delta(E_1-E_m)\delta(E_2-E_n)
|R^{\mathcal{O}}_{mn}|^2}
\supset
\int \d E_3 \d E_4\,
\overline{\rho(E_3)\rho(E_4)}
k_{\mathcal{O}}(E_1,E_2;E_3,E_4),
\ee
through some kernel $k_{\mathcal{O}}$ that can be obtained from fourier transformation of the matter corrections.
For the Saad wormhole, the $\rho(E_3)$ and $\rho(E_4)$ factors contract with each other that leads to a ramp growth at late time.  In general, in the presence of other boundaries, they can contract with other spectral densities. A simple example will be adding a pair of partition function $|Z(\i T)|^2$ to form a three hole sphere, where the two conical defects in \eqref{SaadFig} are glued to the partition functions via a double cone separately. Or one can consider a genus one cylinder wormhole to $|\Tr_E\!\left(\mathcal{O}(T)\mathcal{O}(0)\right)|^2$ by a double cone gluing  between the conical defects from the different disks. 

\item We associate the $c$-type cycles with corrections to the off-diagonal matrix element variance in \eqref{eqn:ETHoffdiag}, consistent with their operator-dependent and decaying behavior at late times. Unlike the $b$ cycle, the $c$-type cycles are absent in the three-holed sphere geometry discussed above. This supports our interpretation that the spectral densities take their smooth values for the $c$-type corrections, so that these corrections contribute to the connected three-boundary correlator only at higher topological order.
\end{itemize}

It would be interesting to test these various time scales in a concrete quantum many-body system. In appendix~\ref{app:syk-numerics}, we give some preliminary numerical results in the SYK model.

\clearpage
\section{Comments on firewalls from wormholes}
\subsection{Review and summary}
A second application \cite{Stanford:2022fdt} of the handle disk to quantum black hole physics is to a version of the typical-state firewall problem \cite{Almheiri:2013hfa}. This version goes as follows. If the thermofield double black hole is evolved forwards in time, the length of the interior $\ell$ grows longer, meaning $p > 0$ where $p$ is the canonical conjugate to $\ell$. Such states have the property that if a perturbation $W$ is added on left boundary, an infaller from the right will still encounter a smooth horizon. On the other hand, if the same black hole is evolved backwards in time, then $p$ will be negative, meaning that the length now grows to the past -- this is a white hole. If a perturbation is added to the left boundary, an infaller from the right will now collide with it:
\begin{equation}\label{fig:firewall}
\includegraphics[valign = c, width = .7\textwidth]{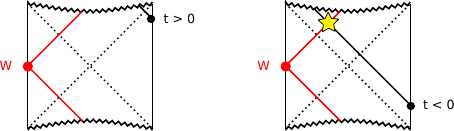}
\end{equation}
In the white hole case, if $|t|$ is large enough, the collision resembles a firewall, right on the horizon. This is a puzzle because in a finite entropy system, evolving very far to the future and evolving very far to the past eventually produce the same class of state, so one does not expect the experience of an infaller observer to be able to distinguish them. Note that there is no contradiction at early times, only for very long times, so the puzzle has the potential to be resolved by a small effect that grows in significance over time.

An idea to resolve this puzzle is to include wormhole effects. In \cite{Stanford:2022fdt} it was proposed that black hole states can tunnel to white hole states and vice versa.\footnote{See also the earlier paper \cite{Iliesiu:2021ari} for related ideas.} Details of this tunneling depend on the choice of bulk slice on which $\ell$ and $p$ are defined in a wormhole geometry, and proposals in the literature have come to different, although qualitatively similar, conclusions \cite{Blommaert:2024ftn,Iliesiu:2024cnh,Cui:2024ibh,Zolfi:2025ieu}. 

Below, we will show that defining $\ell$ using the ``min-cut'' slice introduced by Penington and Witten \cite{Penington:2023dql} leads to a qualitatively {\it different} conclusion: the handle disk describes tunneling between different values of $\ell$, but it approximately preserves $p$. In other words, from the perspective of the min-cut Hilbert space, black holes with large $t$ do not tunnel to white holes, at least in the handle disk approximation.

How is this compatible with the fact that in a finite-entropy system, it is not possible to distinguish far-future evolved states from far-past evolved ones? We believe the key point is the following. The $\ell$ and $p$ operators defined on the min-cut slice do not commute with the $\alpha$ parameters that specify the specific theory within the JT gravity ensemble.\footnote{We are grateful to Henry Maxfield for emphasizing this possibility and for discussions on this point.} In the larger Hilbert space that includes the $\alpha$ sector, it is indeed possible to define operators that can distinguish future from past states {\it forever}.\footnote{We are grateful to Geoff Penington for discussion of a related point.} In other words, from the perspective of the min-cut Hilbert space, there is no puzzle to begin with. Unfortunately, it is hard to see how a similar conclusion could apply to a black hole dual to a specific quantum system. One could try to approach this within JT gravity, and there we expect that the min-cut operators do not have a smooth limit acting on $\alpha$ eigenstates. This casts some doubt on the relevance of the min-cut operators to the actual experience of an infaller.

We believe the typical-state firewall problem remains an important open problem, and that a more solid definition of the infalling observer is needed in order to resolve it.

\subsection{The interior in the min-cut gauge}

Having explained this context, let's now review the min-cut prescription and show that it does not lead to BH $\to$ WH tunneling at the level of the handle disk. An essential point is that on spacetimes with nontrivial topology, there can be topologically different choices of spatial slice connecting the left and right boundaries. The min-cut prescription extends a bra-ket decomposition of the boundary into a similar decomposition of the bulk, by slicing along the fully separating locus of minimal total length. Note that in general, this slice contains multiple disconnected components. For example, with an $S^1$ asymptotic boundary, if we take the bra and ket portions of the boundary to be the top and bottom halves of the $S^1$, then the dashed curves in the diagram below both provide valid cuts:
\begin{equation}\label{mincutfig1}
\begin{tikzpicture}[baseline={([yshift=-0.15cm]current bounding box.center)}]
    \draw[thick,fill=gray!15] (0,0) circle (1.6);
    \draw[thick,fill=white] (0,.65) circle (.4);
    \draw[thick,fill=white] (0,-.65) circle (.4);
    \draw[thick,-{Stealth[length=4pt,width=4pt]}] (0,1.05)
        arc[start angle=90,end angle=0,radius=.4];
    \draw[thick,-{Stealth[length=4pt,width=4pt]}] (0,-1.05)
        arc[start angle=-90,end angle=0,radius=.4];
    \draw[thick,dashed] (1.6,0)
        .. controls (1,0) and (.9,-1.25) .. (0,-1.25)
        .. controls (-.9,-1.25) and (-1,0) .. (-1.6,0);
    \node at (-.85,-1.05) {$\ell$};
\end{tikzpicture}
\hspace{1.2cm}
\begin{tikzpicture}[baseline={([yshift=-0.15cm]current bounding box.center)}]
    \draw[thick,fill=gray!15] (0,0) circle (1.6);
    \draw[thick,fill=white] (0,.65) circle (.4);
    \draw[thick,-{Stealth[length=4pt,width=4pt]}] (0,1.05)
        arc[start angle=90,end angle=0,radius=.4];
    \draw[thick,dashed,fill=white,-{Stealth[length=4pt,width=4pt]}] (.4,-.65)
        arc[start angle=0,end angle=360,radius=.4];
    \node at (0,-.65) {$a$};
    \draw[thick,dashed] (1.6,0) -- (-1.6,0);
    \node[above] at (-.85,0) {$\ell'$};
\end{tikzpicture}
\end{equation}
One has total length $\ell$, and the other has total length $\ell' + a$. Note that in these figures, the two oriented holes should be glued together, to make the handle-disk topology. If we didn't include the closed universe $a$, the slice $\ell'$ by itself would have failed to fully separate the bra and ket regions of the boundary.

Beyond selecting a slice, the min-cut prescription has a convenient mathematical property. Namely, the path integral between asymptotic boundaries and min-cut slices defines an isometry $\mathcal{W}$ from the Marolf Maxfield Hilbert space (parametrized by asymptotic boundary conditions) to the min-cut Hilbert space (parametrized by lengths of open and closed universes).\footnote{This is expected by \cite{Penington:2023dql} to be an isomorphism, but we will not need that property. For discussions about the isomorphism, see \cite{ou}.} The reason for this property is that the condition of minimal total length factorizes between the bra and ket portions of the path integral, as shown in the argument ending with (5.12) of \cite{Penington:2023dql}. In other words, the path integral reduces to gluing together independent computations of the bra and ket spacetimes, each computed with separate conditions that the gluing boundary is a minimal cut within the separate bra or ket spacetime.

We would now like to understand the dynamics of the open universe that is selected by the min-cut prescription. For example, in (\ref{mincutfig1}), from the perspective of the $\ell$ slice the geometry represents an off-diagonal inner product between two tunneling events in the bra and none in the ket. By contrast, from the persepctive of the $\ell'$ slice it looks like a tunneling probability, with one tunneling event in the bra and one in the ket. 

The basic reason why BH $\to$ WH tunneling gets eliminated is that for the regions of moduli space that would correspond to BH $\to$ WH tunneling, the min-cut ends up being $\ell$, rather than $\ell',a$. We can give an intuitive explanation of this as follows. In \cite{Saad:2019pqd}, it was shown that emitting a baby universe of size $a$ can rejuvenate a black hole, by effectively  mapping the age $t$ to 
\begin{equation}
p t \to p t' = p t - \frac{a}{2}.
\end{equation}
Here, the age of a black hole is related to the length (approximately) by $\ell = 2p|t|$, with $t > 0$ corresponding to a black hole and $t < 0$ corresponding to a white hole. So, emitting a baby unverse of size $a$ reduces the age of the black hole by an amount proportional to $a$. If the baby universe is big enough that the resulting age is negative, the final state is a white hole \cite{Stanford:2022fdt}. In order for this to be the case, we need $t > 0$ and $t' < 0$, which means $\ell = 2p t$ and $\ell' = a - 2pt$. But then $\ell'+a = \ell + 2\ell' > \ell$. So the min-cut condition excludes the $\ell'$ slice precisely in the white hole part of the moduli space.

To study the tunneling process more systematically, let's start by decomposing the bulk Hamiltonian (by which we mean the ADM Hamiltonian for either the right or left boundary -- these are equal)
\begin{equation}
H_{\text{bulk}} = H_0 + H_1 + \dots
\end{equation}
Here $H_0 = -\partial_\ell^2 + e^{-\ell}$ is the Hamiltonian in the disk approximation, and $H_1\propto e^{-S_0}$ is the part of the Hamiltonian that either creates or annihilates one baby universe. The question is whether $H_1$ can map black hole states to white hole states, and to assess this we will compute its matrix elements $\langle \ell',a|H_1|\ell\rangle$. To organize the calculation, we will use the notation $\mathcal{W}$ from \cite{Penington:2023dql} to define the map from a boundary state to a bulk state in the min-cut gauge. In particular, the bulk image of the boundary thermofield double state preparation is
\begin{align}\label{preparation}
\mathcal{W}|e^{-\tau H}\rangle &= \begin{tikzpicture}[scale=0.6, rotate=0, baseline={([yshift=-0.15cm]current bounding box.center)}]
    \path[fill=gray!15] (-2,0) to[out=10,in=170] (2,0)
        arc[start angle=0,end angle=-180,radius=2] -- cycle;
    \draw[thick] (2,0) arc[start angle=0,end angle=-180,radius=2]
        node[midway,below] {$\tau$};
    \draw[thick,dashed] (-2,0) to[out=10,in=170]
        node[midway,above] {$\ell$} (2,0);
\end{tikzpicture} \hspace{5pt} + \hspace{5pt}  \begin{tikzpicture}[scale=0.6, rotate=0, baseline={([yshift=-0.15cm]current bounding box.center)}]
    \path[fill=gray!15] (-2,0) to[out=10,in=170] (2,0)
        arc[start angle=0,end angle=-180,radius=2] -- cycle;
    \draw[thick] (2,0) arc[start angle=0,end angle=-180,radius=2]
        node[midway,below] {$\tau$};
    \draw[thick,dashed,fill=white] (0,-.85) circle (.5) node {$a$};
    \draw[thick,dashed] (-2,0) to[out=10,in=170]
        node[midway,above] {$\ell'$} (2,0);
    \draw[thick, dotted] plot[smooth, tension = 1] coordinates {(-2,0) (0,-1.75) (2,0)};
    \draw[] (-1.1,-.7) node {$\ell$}; 
\end{tikzpicture} + \dots \\
&= e^{\frac{S_0}{2}}\int \d \ell\, \Psi_{\tau}(\ell)|\ell\rangle + e^{-\frac{S_0}{2}}\int_{\ell' + a < \ell}\d\ell \d\ell'(a\d a)\,\Psi_{\tau}(\ell) B(\ell,\ell',a) |\ell',a\rangle + \dots \label{startfrom}
\end{align}
Here, $\Psi_\tau(\ell)$ is the Hartle-Hawking wave function for the disk topology \cite{Yang:2018gdb}, and $B(\ell,\ell',a)$ is the baby universe emission amplitude \cite{Saad:2019pqd}. Explicitly, in our conventions \cite{Stanford:2022fdt},
\begin{align}
\Psi_\tau(\ell)
&\equiv
\begin{tikzpicture}[scale=.48,baseline={([yshift=-.1cm]current bounding box.center)}]
    \path[fill=gray!15] (-1.5,0) arc[start angle=180,end angle=360,radius=1.5] -- cycle;
    \draw[thick] (-1.5,0) arc[start angle=180,end angle=360,radius=1.5]
        node[midway,below] {$\tau$};
    \draw[thick] (-1.5,0) -- (1.5,0)
        node[midway,above] {$\ell$};
\end{tikzpicture}
=\int_0^\infty \d E\,\rho(E)e^{-\tau E}\langle\ell|E\rangle,\notag\\[-2pt]
&\hspace{1cm}
\langle\ell|E\rangle=2^{3/2}K_{2\i\sqrt E}(2e^{-\ell/2}),
\qquad \rho(E)=\frac{\sinh(2\pi\sqrt E)}{(2\pi)^2},
\label{eq:HHwavefunction}\\[4pt]
B(\ell,\ell',a)
&\equiv
\begin{tikzpicture}[scale=.58,baseline={([yshift=-.1cm]current bounding box.center)}]
    \draw[thick,fill=gray!15] (-1.55,0)
        .. controls (-.8,.9) and (.8,.9) .. (1.55,0)
        .. controls (.8,-.9) and (-.8,-.9) .. cycle;
    \draw[thick,fill=white] (0,0) circle (.42) node {$a$};
    \node at (1.3,.7) {$\ell'$};
    \node at (1.2,-.7) {$\ell$};
\end{tikzpicture}
=\int_0^\infty \d E\,\frac{\cos(a\sqrt E)}{2\pi\sqrt E}
\langle\ell'|E\rangle\langle E|\ell\rangle\notag\\[-2pt]
&=2K_0\!\left(2\sqrt{e^{-\ell}+e^{-\ell'}
+2e^{-(\ell+\ell')/2}\cosh(a/2)}\right).
\label{eq:Bemission}
\end{align}

With this setup, we can now check that BH $\to$ WH tunnelling doesn't take place. We will do so in two different ways. First, one can start from (\ref{startfrom}), continue $\tau\to\tau+\i t$ and integrate over $\tau$ to approximately fix the energy to $E$~\cite{Stanford:2022fdt}. At late positive times, this prepares an expanding wave packet $\psi_{E,\i t}(\ell)$ whose phase is $e^{\i\sqrt{E}\ell}$. For large lengths with $\ell>\ell'+a$, (\ref{eq:Bemission}) gives $B(\ell,\ell',a)=\ell'+O(1)$. The one-baby-universe component of (\ref{preparation}) therefore becomes,
\begin{align}
|\psi^{(1)}_{E,\i t}\rangle
&\simeq e^{-S_0/2}\int \d\ell'\,a\d a\,\ell'|\ell',a\rangle
\int_{\ell'+a}^{\infty}\d\ell\,\psi_{E,\i t}(\ell)\notag\\
&\simeq e^{-S_0/2}\int \d\ell'\,a\d a\,
\frac{\i\ell'}{\sqrt{E}}\psi_{E,\i t}(\ell'+a)|\ell',a\rangle.
\label{eq:expanding-baby-packet}
\end{align}
Since the resulting wave function has phase $e^{\i\sqrt{E}\ell'}$ at fixed $a$, the final open-universe states remain expanding at this order.\footnote{Notice that the bulk state receives an order-one change at times of order $e^{S_0/2}$. This was pointed out independently by Masamichi Miyaji \cite{miyaji}.}

We will now use a second method, by studying the matrix elements of $H_1$. To do so, one can use the fact that the explicit derivative with respect to $\tau$ in (\ref{startfrom}) should agree with the action of the bulk Hamiltonian:
\begin{align}
\frac{\d }{\d\tau} \mathcal{W}|e^{-\tau H}\rangle &= -\mathcal{W}H|e^{-\tau H}\rangle \\ &= -H_{\text{bulk}}\mathcal{W}|e^{-\tau H}\rangle\\
&=-(H_0 + H_1 + \dots)\mathcal{W}|e^{-\tau H}\rangle.
\end{align}
Contracting with $\langle\ell',a|$ and keeping the leading one-baby contribution gives
\begin{equation}
\partial_\tau \int_{\ell'+a}^\infty \d\ell \Psi_\tau(\ell)B(\ell,\ell',a) = \left(\partial_{\ell'}^2-e^{-\ell'}\right)
\int_{\ell'+a}^{\infty}\d\ell\,\Psi_\tau(\ell)B(\ell,\ell',a) - e^{S_0}\int_{-\infty}^\infty\d\ell\,\Psi_\tau(\ell)
\langle\ell',a|H_1|\ell\rangle.
\end{equation}
One can insert the Schrodinger equation for the disk wave function
\begin{equation}
-\partial_\tau\Psi_\tau(\ell)
=\left(-\partial_\ell^2+e^{-\ell}\right)\Psi_\tau(\ell)
\end{equation}
and integrate twice by parts in $\ell$ to get
\begin{equation}\label{stepstep}
e^{S_0}\langle\ell',a|H_1|\ell\rangle =\left(H_{0,\ell}-H_{0,\ell'}\right)\left[\Theta(\ell-\ell'-a)B(\ell,\ell',a)\right].
\end{equation}
The formula for $B$ as an integral over energies in (\ref{eq:Bemission}) makes it clear that $(H_{0,\ell}-H_{0,\ell'})B=0$, so only derivatives of the step function contribute in (\ref{stepstep}). The two $\delta'$ terms cancel, leaving
\begin{align}\label{matrixel}
e^{S_0}\langle\ell',a|H_1|\ell\rangle
&=-2\delta(\ell-\ell'-a)
  (\partial_\ell+\partial_{\ell'})B(\ell,\ell',a)\notag\\
&=-2\delta(\ell-\ell'-a)\sqrt{8e^{-\ell'}(1+e^{-a})}\,
K_1\!\left(\sqrt{8e^{-\ell'}(1+e^{-a})}\right)
.
\end{align}
This is our final formula for the matrix elements of $H_1$, the leading part of the bulk Hamiltonian that describes single baby-universe emission.

For large positive $\ell'$, the RHS of (\ref{matrixel}) approaches $-2\delta(\ell-\ell'-a)$. For wave packets supported in this region, emission therefore acts approximately as a translation in $\ell$, preserving the momentum $p$:
\begin{equation}
\langle p',a|H_1|p\rangle\simeq-2e^{-S_0}e^{\i p a}\delta(p-p'), \hspace{20pt} (\ell' \gg 1).
\end{equation}
The fact that the momentum is preserved in this limit means that an expanding (BH) state does not tunnel to a contracting (WH) state with large $\ell'$. 

In the rest of this section, we will try to understand how this is compatible with the statement that in a finite entropy system, there is no way to distinguigh states evolved with very large positive vs.~negative time. Of course, one logical possibility is that in the min-cut Hilbert space, BH $\to$ WH tunneling can happen using higher topology tunneling processes. Let's put this possibility aside and instead consider the possibility that in the min-cut gauge, the momentum conjugate to $\ell$ can distinguish forwards-evolved from backwards-evolved states, even with very long evolution times. As a first step, we would like to check that this is possible at the level of linear algebra, by writing down an operator that can distinguish past from future. In pure JT gravity with no open universe, the $\alpha$ basis for the Hilbert space of closed universes (sometimes called the Marolf-Maxfield Hilbert space \cite{Marolf:2020xie}) is
\be
|\{E_i\}\rangle
\ee
where $E_1 < E_2 < E_3<\dots$ are the energy levels. In the sector with one open interval, we keep track of the energy levels and we also have a factor that tells us which of the possible energy states the open universe is occupying:
\be\label{nE}
|n;\{E_i\}\rangle 
\ee
where 
\begin{align}
H_L|n;\{E_i\}\rangle  &= E_n|n;\{E_i\}\rangle\\
H_R|n;\{E_i\}\rangle &= E_n|n;\{E_i\}\rangle.
\end{align}
We can define an operator $\psi(\tau)$ that creates a TFD state of one open universe:
\be
\psi(\tau)|\{E_i\}\rangle = \sum_{n}e^{-\tau E_n}|n;\{E_i\}\rangle.
\ee
Acting on this Hilbert space, the operator $\text{sgn}(T)$ can distinguish positive time states from negative time states, where
\be
T = \sum_n |n\rangle\langle n|\otimes t_n
\ee
and where $t_n$ is the momentum conjugate to $E_n$, $[E_n,t_m] = -\i\delta_{mn}$. The $T$ operator functions as a clock, because it satisfies
\be
[H,T] = -\i
\ee
where $H$ could be either $H_L$ or $H_R$. It is interesting to understand how this fails in the case where the energies are fixed to definite values, leaving a discrete Hilbert space spanned by $|n\rangle$ in which clock recurrences are inevitable. In this case, the $T$ operator is ill-defined. The variance of the $t_n$ operators diverge, and their expectation values depend on how the limit to a fixed $E_n$ state is approached.

The min-cut operators share with $T$ an important property, which is that they do not commute with the alpha parameters (in this case, the energies). To see this, let $Z(b)$ insert a closed geodesic boundary of length $b$. This operator is a function of the energies $E_i$. Consider the connected matrix element between open universe states with no closed universes. To define the matrix element in the min-cut gauge, we requiring both open slices to be minimal, which gives the restrictinos $\ell'<\ell+b$ and $\ell<\ell'+b$, so 
\begin{equation}
\langle\ell'|Z(b)|\ell\rangle_{\rm{conn}}
 =e^{-S_0}\Theta\left(b-|\ell-\ell'|\right)B(\ell,\ell',b)+\dots.
 \end{equation}
This leads to a non-vanishing commutator with the min-cut length operator $\ell$. In other words, simple operators on the min-cut slice are not diagonal in the $\alpha$ basis.
A consequence of this is that the average over $\alpha$ parameters of the expectation value of min-cut operators will generally not be the same as the expectation value in the Hartle-Hawking state. So, even if an infaller has zero probability of detecting a firewall if they jump into a black hole with a background Hartle-Hawking state of the closed universes, they might still encounter one in a different state of the closed universes.

In fact, we can see this explicitly from (\ref{preparation}). If the baby universe $a$ connects to a $Z(a)$ operator in the initial state of closed universe, then the min-cut restriction changes to $\ell' < \ell + a$ rather than $\ell' + a < \ell$. This includes the white-hole part of the baby universe emission process. If we try to approach an alpha state by making a narrow coherent state for $Z(b)$, then the likelihood of this baby universe process will increase, and we expect that simple bulk operators in the min-cut Hilbert space will not have good limiting behavior in $\alpha$ states.

\subsection{Other attempts to define \texorpdfstring{$\ell$}{l}}\label{sub:other_attempts}
In this section we will show a no-go-theorem for a definition of an $\ell$ operator in JT gravity with a certain set of desirable properties. We will use $(\psi'|\psi)$ to denote the Marolf-Maxfield inner product, defined as the path integral between asymptotic boundary conditions $\psi$ and $\psi'$. For our purposes, these asymptotic states will contain one open universe, possibly together with an arbitrary number of closed universes. 

We will assume that $\ell$ is defined (by some geometric prescription) as a path integral insertion that makes sense for each geometry contributing to the path integral. One can then define $\Pi_{\ell\in L}$ as an indicator function that selects path integral configurations in which $\ell$ belongs to the subet $L\subset \mathbb{R}$. We will use the suggestive notation $(\psi'|\Pi_{\ell\in L}|\psi)$ for the path integral with this insertion. One might hope that these matrix elements define a positive operator that commutes with the $\alpha$ parameters. In other words, the full set of desirable properties is
\begin{enumerate}
\item {\it Geometric definition}: For each geometry $M$, the prescription assigns a length $\ell$, or more generally a probability measure $p_M$ on lengths. To insert $\Pi_{\ell \in L}$ into the path integral, we just reweight each configuration by a factor of $p_M(L)$. On the disk topology, $p_M(\ell)$ should be a delta function supported on the unique geodesic.\footnote{In making the no-go theorem we can restrict to real geometries, but more generally in JT one can choose a contour where all LR geodesics are real.}
\item {\it Positivity}: $(\psi'|\Pi|\psi)$ defines a non-negative operator on the Marolf-Maxfield Hilbert space.
\item {\it Commutation with $\alpha$ parameters}: $(\psi'Z|\Pi|\psi) = (\psi'|\Pi|Z\psi)$.
\end{enumerate}
As a first observation, note that no proposal in the literature satisfies all three of these properties.
\begin{itemize}

\item The min-cut definition satisfies 1 and 2 but not 3. 

\item The proposal by \cite{Iliesiu:2024cnh} satisfies 2 and 3 but not 1. 

\item For a proposal that satisfies 1 and 3 but not 2, one can pick the shortest curve connecting the L and R anchor points.\footnote{This is different from the min-cut prescription, because we don't require the curve to separate the geometry into two pieces. And, correspondingly, we don't count any cuts through closed universes towards the total length. This means that this definition of the length is not affected if we move a closed universe operator $Z$ from bra to ket. In other words, this length commutes with the $\alpha$ sector. This definition of length was considered in \cite{Iliesiu:2024cnh}, where it was also pointed out that it might not define a good operator.}  AI \cite{AI} checked that indeed, the corresponding probability that the length is less than $\ell_0$ can be negative, if we compute it in an appropriate superposition of states in which the lengths would be strictly greater than $\ell_0$ in the disk approximation.
\end{itemize}
In fact, it turns out that at least in JT gravity, 1,2,3 are actually incompatible. We asked AI \cite{AI} to prove this incompatibility, and we will present its argument in appendix \ref{appNoGo}. This argument involves JT in the low temperature regime, and seems far removed from the discussion of firewalls, but of course it still counts as a no-go theorem.

Here we will point out a simple example of a well-defined path integral insertion that does not define a good operator on the Marolf-Maxfield Hilbert space. The example is just the original Marolf-Maxfield model \cite{Marolf:2020xie}, where
\begin{equation}
\langle e^{u Z}\rangle = \exp \left[\lambda \exp\left(e^{S_\partial - S_0}u\right)\right], \hspace{20pt} \lambda = \frac{e^{2S_0}}{1-e^{-2S_0}}.
\end{equation}
This defines a distribution where $Z$ is supported on values $e^{S_{\partial} - S_0}\times\{0,1,2,3,\dots\}$. For the case $S_\partial = S_0$, we only get integer $Z$ so $|\sin(\pi Z))$ is a null state. But if we change $S_0$ or $S_\partial$ independently, this is no longer true. Small changes to $S_0$ correspond to inserting the Euler characteristic into the path integral. This means that the such an insertion does not define an operator on the Marolf-Maxfield Hilbert space. To connect to the failure of positivity, one can try to define a projector $\Pi_1$ that projects onto Euler characteristic one. Then $(\emptyset|\Pi_1|\emptyset) = (Z|\Pi_1|Z) = 0 $ but $(\emptyset |\Pi_1|Z) \neq 0$, so $\Pi_1$ is not positive.

\subsection{Other attempts to define the infaller}
In the above, we have mainly discussed the fate of the infalling observer indirectly, through the behavior of the operators $\ell$ and $p$. However, these operators are not directly observable, and one might hope that if we formulate a physical question directly, this ambiguity will not arise. Unfortunately, our attempts to do so have not succeeded, and here we will summarize our understanding of the challenge. 

A starting point is to model the observer as a path integral insertion, e.g.~a partial ANEC operator, integrated along the portion of a null geodesic that starts at a jumping off point on the right boundary and falls into the black hole. In principle, this defines a functional that one can insert into the gravitational path integral. The problem is that in general the answer depends on the choice of null geodesic. In a two-dimensional spacetime, it might seem that a null geodesic is uniquely identified by a starting point on the boundary. However, this is only true for a given choice of Lorentzian section through the complexified bulk. Different choices of Lorentzian section are possible, as illustrated by the figures below.
\begin{equation}
\begin{tikzpicture}[baseline={([yshift=-0.15cm]current bounding box.center)}]
    \draw[thick,fill=gray!15] (0,0) circle (1.6);
    \draw[thick, dashed] (1.6,0) -- (-1.6,0);
    \fill ({180+deg(0.1)}:1.6) circle (2pt);
    \fill ({180-deg(0.1)}:1.6) circle (2pt);
    \draw[thick,fill=white] (1.6,0) circle (2.5pt);
    \node at (0,-1.95) {(a)};
\end{tikzpicture}
\hspace{.7cm}
\begin{tikzpicture}[baseline={([yshift=-0.15cm]current bounding box.center)}]
    \draw[thick,fill=gray!15] (0,0) circle (1.6);
    \draw[thick, dashed] (1.6,0) arc[start angle=90,end angle={90+deg(0.3)},radius={1.6/tan(deg(0.15))}];
    \fill ({180+deg(0.1)}:1.6) circle (2pt);
    \fill ({180-deg(0.1)}:1.6) circle (2pt);
    \draw[thick,fill=white] (1.6,0) circle (2.5pt);
    \node at (0,-1.95) {(b)};
\end{tikzpicture}
\hspace{.7cm}
\begin{tikzpicture}[baseline={([yshift=-0.15cm]current bounding box.center)}]
    \draw[thick,fill=gray!15] (0,0) circle (1.6);
    \draw[thick,fill=white] (0,.65) circle (.4);
    \draw[thick,fill=white] (0,-.65) circle (.4);
    \draw[thick,-{Stealth[length=4pt,width=4pt]}] (0,1.05)
        arc[start angle=90,end angle=0,radius=.4];
    \draw[thick,-{Stealth[length=4pt,width=4pt]}] (0,-1.05)
        arc[start angle=-90,end angle=0,radius=.4];
    \draw[thick,dashed] (1.6,0) -- (-1.6,0);
    \fill ({180+deg(0.1)}:1.6) circle (2pt);
    \fill ({180-deg(0.1)}:1.6) circle (2pt);
    \draw[thick,fill=white] (1.6,0) circle (2.5pt);
    \node at (0,-1.95) {(c)};
\end{tikzpicture}
\hspace{.7cm}
\begin{tikzpicture}[baseline={([yshift=-0.15cm]current bounding box.center)}]
    \draw[thick,fill=gray!15] (0,0) circle (1.6);
    \draw[thick,fill=white] (0,.65) circle (.4);
    \draw[thick,fill=white] (0,-.65) circle (.4);
    \draw[thick,-{Stealth[length=4pt,width=4pt]}] (0,1.05)
        arc[start angle=90,end angle=0,radius=.4];
    \draw[thick,-{Stealth[length=4pt,width=4pt]}] (0,-1.05)
        arc[start angle=-90,end angle=0,radius=.4];
    \draw[thick,dashed] (1.6,0)
        .. controls (1,0) and (.9,-1.25) .. (0,-1.25)
        .. controls (-.9,-1.25) and (-1,0) .. (-1.6,0);
    \fill ({180+deg(0.1)}:1.6) circle (2pt);
    \fill ({180-deg(0.1)}:1.6) circle (2pt);
    \draw[thick,fill=white] (1.6,0) circle (2.5pt);
    \node at (0,-1.95) {(d)};
\end{tikzpicture}
\end{equation}
In these figures, the black dots on the left denote boundary operators that create or annihilate a bulk particle. The white dot marks the infaller’s starting point. Different dashed slices through the Euclidean geometry can be extended to different Lorentzian spacetimes. 

Figures (a,b) represent the disk topology in JT gravity. The dashed slice in (a) and its Lorentzian extension contain the bulk particle created by the black insertions, but the one in (b) does not. An interpretation of this difference is that the interior bulk operator is a two sided operator, which does not commute with the black dot on the L side \cite{Marolf:2012xe,Maldacena:2013xja}.  

Figures (c,d) represent the handle disk geometry obtained by identifying the marked circles. For this case, even if we fix the endpoints of the dashed slice, there are topologically distinct choices that give different Lorentzian extensions. Both will contain the particle, but it will have a different boost relative to the infalling observer.\footnote{As a concrete example, we can use the semiclassical geometry of the Saad wormhole discussed in Section \ref{sec:Saad}  and compare between the slice where operator $\mathcal{O}$ goes through and the slice from a Dehn twist along the $s$ cycle. With respect to the right infaller, the two images of the left operator are differ by a relative boost of amount $T_{\rm rel}$.} So apparently, we have an ambiguity similar to the situation with defining $\ell$. More input seems to be needed.

Of course, it is not clear that a ``firewall operator,'' defined to distinguish firewall states from smooth states, should exist~\cite{Papadodimas:2012aq,VanRaamsdonk:2013sza,Papadodimas:2013jku,Susskind:2013lpa,Papadodimas:2015xma,Akers:2022qdl}. Indeed, the existence of such an operator for CFT $R$ seems to be in tension with the idea that if we entangle $R$ with $L$ in the thermofield double state, then the fate of an infaller from $R$ depends on actions taken on $L$. To emphasize the point, suppose that we go a step further and take the $LR$ two-sided thermofield double black hole, couple it to a bath of the same temperature, and evolve the right system more than a Page time either into the future or to the past:
\begin{equation}\label{fig:firewallBath}
\adjustbox{margin=2pt,valign=c}{%
\definecolor{bathboundary}{RGB}{110,139,153}%
\definecolor{bathtext}{RGB}{65,90,102}%
\begin{tikzpicture}[
    geometry line/.style={draw=black,line width=1.1pt,line cap=round},
    bath region/.style={draw=bathboundary,fill=cyan!6,line width=0.7pt},
    horizon/.style={draw=black!65,dotted,line width=0.7pt},
    matter line/.style={draw=red!70!black,line width=1.1pt,line cap=round},
    singularity/.style={draw=black,line width=1.15pt,decorate,
      decoration={zigzag,segment length=3.2pt,amplitude=0.75pt}},
    every node/.style={inner sep=1pt}
  ]
  \def\diagramhalfsize{1.40}
  \def\singularitysag{0.24}
  \def\bathwidth{1.40}
  \def\paneloffset{6.50}
  \def\futuretime{1.05}
  \def\pasttime{-0.90}
  \def\perturbationdotradius{3pt}
  \def\infalldotradius{2.5pt}
  \def\collisionradius{8pt}

  \foreach \panel/\infallery in {0/\futuretime,1/\pasttime} {
    \begin{scope}[shift={({\panel*\paneloffset},0)}]
      \foreach \sign in {-1,1} {
        \path[bath region]
          ({\sign*\diagramhalfsize},\diagramhalfsize) --
          ({\sign*(\diagramhalfsize+\bathwidth)},0) --
          ({\sign*\diagramhalfsize},-\diagramhalfsize) -- cycle;
        \node[text=bathtext,font=\scriptsize]
          at ({\sign*(\diagramhalfsize+0.69*\bathwidth)},0) {bath};
      }

      \begin{scope}
        \clip
          (-\diagramhalfsize,-\diagramhalfsize) --
          (-\diagramhalfsize,\diagramhalfsize)
          .. controls ({-0.55*\diagramhalfsize},
                       {\diagramhalfsize-\singularitysag})
                  and ({0.55*\diagramhalfsize},
                       {\diagramhalfsize-\singularitysag}) ..
          (\diagramhalfsize,\diagramhalfsize) --
          (\diagramhalfsize,-\diagramhalfsize)
          .. controls ({0.55*\diagramhalfsize},
                       {-\diagramhalfsize+\singularitysag})
                  and ({-0.55*\diagramhalfsize},
                       {-\diagramhalfsize+\singularitysag}) ..
          (-\diagramhalfsize,-\diagramhalfsize) -- cycle;

        \draw[horizon]
          (-\diagramhalfsize,-\diagramhalfsize) --
          (\diagramhalfsize,\diagramhalfsize);
        \draw[horizon]
          (-\diagramhalfsize,\diagramhalfsize) --
          (\diagramhalfsize,-\diagramhalfsize);
        \draw[matter line]
          (0,\diagramhalfsize) -- (-\diagramhalfsize,0) --
          (0,-\diagramhalfsize);
        \draw[geometry line]
          (\diagramhalfsize,\infallery) --
          (-\diagramhalfsize,{\infallery+2*\diagramhalfsize});
      \end{scope}

      \foreach \sign in {-1,1} {
        \draw[geometry line]
          ({\sign*\diagramhalfsize},-\diagramhalfsize) --
          ({\sign*\diagramhalfsize},\diagramhalfsize);
        \draw[singularity]
          (-\diagramhalfsize,{\sign*\diagramhalfsize})
          .. controls ({-0.55*\diagramhalfsize},
                       {\sign*(\diagramhalfsize-\singularitysag)})
                  and ({0.55*\diagramhalfsize},
                       {\sign*(\diagramhalfsize-\singularitysag)}) ..
          (\diagramhalfsize,{\sign*\diagramhalfsize});
      }

      \fill[red!70!black] (-\diagramhalfsize,0)
        circle[radius=\perturbationdotradius];
      \node[left=4pt,text=red!70!black,font=\small]
        at (-\diagramhalfsize,0) {$W$};
      \fill[black] (\diagramhalfsize,\infallery)
        circle[radius=\infalldotradius];

      \ifnum\panel=1
        \node[star,star points=5,star point ratio=2,
              minimum size={2*\collisionradius},inner sep=0pt,
              draw=black,line width=0.7pt,fill=yellow]
          at ({\infallery/2},{\diagramhalfsize+\infallery/2}) {};
        \node at (0,{-\diagramhalfsize-0.42}) {$t<0$};
      \else
        \node at (0,{-\diagramhalfsize-0.42}) {$t>0$};
      \fi
    \end{scope}
  }
\end{tikzpicture}%
}
\end{equation}
As in (\ref{fig:firewall}), for the past states,  a perturbation on the left causes a firewall collision for the right infaller, while for the future states, the infaller still experiences a smooth horizon.\footnote{Notice that here the states are not typical, and there is no apparent puzzle with the Penrose diagram.} But the $LR$ CFT density matrix approaches the same factorized limit for large $\pm t$.\footnote{Notice that the mutual information between the $LR$ CFT vanishes for large $|t|$, and the state on each side is time independent due to the boost isometry.} Apparently the description of the interior (or at least the interior sketched here) now depends on the bath as well as $LR$.

\section*{Acknowledgements}
We are grateful to Henry Maxfield for initial collaboration and to Juan Maldacena, Geoff Penington, Steve Shenker, and Edward Witten for discussions. This work was supported in part by DOE grant DE-SC0026143 and by a
grant from the Simons foundation (926198, DS). ZY is supported by NSFC Grant No.12447108, 12342501, and by Tsinghua University Dushi Program (No.20251080043 and No.20261080110).
\appendix

\section{Doubled Hilbert space}\label{app:doubled Hilbert space}
In this appendix, we review the notations for the doubled Hilbert space, following \cite{Gu:2021xaj}. We will only consider the bosonic case.

Let $\mathcal{H}$ to be a Hilbert space, and $\mathcal{H}^*$ to be its dual. Let $\mathbb{L}(\mathcal{H})$ and $\mathbb{L}(\mathcal{H}^*)$ to be the algebra of operators acting on $\mathcal{H}$ and $\mathcal{H}^*$ respectively. The doubled Hilbert space $\mathcal{H}\otimes \mathcal{H}^*$ is isomorphic to $\mathbb{L}(\mathcal{H})$. This means a state $|A\rangle$ in the doubled Hilbert space can be map to an operator $A$ in $\mathbb{L}(\mathcal{H})$, and the inner product on the doubled Hilbert space is given by the Hilbert-Schmidt inner product:
\be
\langle A|B\rangle=\Tr_{\mathcal{H}} ( A^{\dagger} B).
\ee

The operator algebra $\mathbb{L}(\mathcal{H}\otimes\mathcal{H}^*)$ is isomorphic to $\mathbb{L}(\mathcal{H})\otimes \mathbb{L}(\mathcal{H}^*)$, and the action of an element $X_L Y_R \in \mathbb{L}(\mathcal{H})\otimes \mathbb{L}(\mathcal{H}^*)$ is the following:
\be
X_L Y_R|A\rangle=|XAY\rangle,\quad  X_L Y_R Z_L W_R= (XZ)_L (WY)_R,\quad (X_L Y_R)^{\dagger}=X^{\dagger}_L Y^{\dagger}_R.
\ee
where 
\be
X_L\equiv X\otimes 1, ~~~Y_R\equiv 1\otimes Y^*.
\ee
where $Y^*\in \mathbb{L}(\mathcal{H}^*)$. Here $Y^*$ denotes the dual/transpose of $Y\in\mathbb{L}(\mathcal{H})$, which is a linear anti-homomorphism \be
\mathbb{L}(\mathcal{H})\longrightarrow\mathbb{L}(\mathcal{H}^*),
\qquad
(YZ)^*=Z^*Y^*,\qquad (\lambda Y)^*=\lambda Y^*.
\ee
It should not be confused with the adjoint operation (an antilinear anti-homomorphism) of $\mathbb{L}(\mathcal{H})\longrightarrow \mathbb{L}(\mathcal{H}),$ which is denoted as $\dagger$.

The trace in the doubled Hilbert space is related to the product of traces in the original Hilbert spaces:
\be
\Tr_{\mathcal{H}\otimes \mathcal{H}^*}(X_L Y_R)=\Tr_{\mathcal{H}} (X) \Tr_{\mathcal{H}^*}(Y^*)=\Tr_{\mathcal{H}} (X) \Tr_{\mathcal{H}}(Y),
\ee
and we have
\be
\Tr_{\mathcal{H}^*}(Y^*)=\Tr_{\mathcal{H}}(Y).
\ee

\section{ETH wormhole}\label{sec:ETHwh}
In this appendix, we review the cutting and gluing procedure for the ETH wormhole following \cite{Stanford:2020wkf}. The ETH wormhole is a generalization of the double cone wormhole that contributes to the square of two point function. It has two asymptotic boundaries, and each boundary contains a pair of operators with time separation $T$. 

To provide some motivations, let's consider writing the square of two point function into a trace inside the doubled Hilbert space:
\begin{equation}\label{eqn:2pts}
    \tr_{\mathcal{H}}\, \left( e^{\i H t} V e^{-\i H t} W\right)\tr_{\mathcal{H}^*}\left(\,{  e^{-\i H^* t} V^* e^{\i H^* t} W^*}\right)=\tr_{\mathcal{H}\otimes \mathcal{H}^*}\!\left(e^{\i(H_R-H_L)T}
      { W_LW_R}
      e^{-\i(H_R-H_L)T}
      { V_LV_R}
    \right).
\end{equation}
We've taken $V,W$ to be hermitian.
Here $V_LV_R$ and $W_LW_R$ are operators acting on the doubled Hilbert space, and $H_R-H_L$ generates a boost evolution in the doubled Hilbert space.
In principle, to calculate the trace, we have to sum over all states in the doubled Hilbert space. But for a fully chaotic system, we expect only the boost invariant states could survive in the trace at late time. 
In a microscopic theory, a complete basis of the boost invariant states are given by the product of energy eigenstates $|E_n\rangle_L|E_n\rangle_R$. However, those states do not have a large $N$ limit. Instead, one can consider their superpositions, which are the TFD states. More precisely, we can consider the wave packets/coherent states labelled by the energy $E$ and relative time shift $t$ with uncertainty $\delta$: 
\be\label{eqn:coherent state}
 |E,t\rangle={1\over ( 2\pi \delta^2)^{1\over 4}\rho(E)^{1\over 2}}| e^{-{(E-H)^2\over 4\delta^2}-\i H t}\rangle.
 \ee
In the smooth large-$N$ limit, the states span the projector to the boost invariant states, with phase-space measure $\d E\,\d t/(2\pi)$. Inserting these states into the trace, we have:
\begin{equation}\label{eqn:boostinsertion}
  \eqref{eqn:2pts}\supset \int {\d E_1 \d t_1\over 2\pi} {\d E_2 \d t_2\over 2\pi} \langle E_1,t_1| { V_LV_R}|E_2,t_2\rangle\langle E_2,t_2|W_LW_R|E_1,t_1\rangle.
\end{equation}
The energy integrals can be fixed with boundary condition, and we consider $E_1\approx E_2\approx E$. The $t_{1,2}$ integral are controlled by the semiclassical decay of operators  $V,W$, and when the operators are heavy, $ t_1\approx t_2\approx 0$. This leads to a finite non-perturbative contribution to the two point function square:
\begin{equation}\label{eqn:microETH}
  \eqref{eqn:2pts}\supset \langle VV\rangle_E \langle WW\rangle_E.
\end{equation}
We would like to understand this contribution from wormholes.

To construct the ETH wormhole, let's first look at the semiclassical geometry \eqref{gluingFig}. We can cut the geometry into three pieces as follows:
\begin{equation}\label{cutFig}
  \adjustbox{margin=2pt,scale=.8,valign=c}{%
\begin{tikzpicture}[
    region fill/.style={fill=black!7,draw=none},
    overlap fill/.style={fill=black!16,draw=none},
    geometry arc/.style={draw=black,line width=1.1pt,line cap=round},
    dashed separator/.style={draw=black!65,dashed,line width=0.75pt,line cap=round},
    matter line/.style={draw=red!70!black,line width=1.5pt,line cap=round},
    region label/.style={font=\normalsize},
    operator label/.style={font=\normalsize,inner sep=0pt}
  ]
  \def\matterhalfheight{1.35}
  \def\leftarcsweep{250}
  \def\rightarcsweep{250}
  \def\centerdotradius{2.2pt}
  \def\regionlabeloffset{0.95}
  \def\operatorlabeloffset{0.40}
  \def\sidepaneloffset{5.6}
  \def\cutgap{0.52}

  \pgfmathsetmacro{\leftalpha}{(360-\leftarcsweep)/2}
  \pgfmathsetmacro{\rightalpha}{(360-\rightarcsweep)/2}
  \pgfmathsetmacro{\leftradius}{\matterhalfheight/sin(\leftalpha)}
  \pgfmathsetmacro{\rightradius}{\matterhalfheight/sin(\rightalpha)}
  \pgfmathsetmacro{\leftcenterx}{-\leftradius*cos(\leftalpha)}
  \pgfmathsetmacro{\rightcenterx}{\rightradius*cos(\rightalpha)}
  \pgfmathsetmacro{\bulkradius}{max(\leftradius,\rightradius)}
  \pgfmathsetmacro{\topcaplabelx}{\leftcenterx-0.23}
  \pgfmathsetmacro{\bottomcaplabelx}{\rightcenterx+0.23}

  \begin{scope}[rotate=90]
    \fill[region fill]
      (0,\matterhalfheight)
      arc[start angle=\leftalpha,
          delta angle=\leftarcsweep,
          radius={\leftradius cm}]
      -- cycle;

    \fill[region fill]
      (0,\matterhalfheight)
      arc[start angle={180-\rightalpha},
          delta angle={-\rightarcsweep},
          radius={\rightradius cm}]
      -- cycle;

    \begin{scope}
      \clip
        (0,\matterhalfheight)
        arc[start angle=\leftalpha,
            delta angle=\leftarcsweep,
            radius={\leftradius cm}]
        -- cycle
        (0,\matterhalfheight)
        arc[start angle={180-\rightalpha},
            delta angle={-\rightarcsweep},
            radius={\rightradius cm}]
        -- cycle;
      \fill[overlap fill]
        (\leftcenterx,-\bulkradius) rectangle
        (\rightcenterx,\bulkradius);
    \end{scope}

    \draw[geometry arc]
      (0,\matterhalfheight)
      arc[start angle=\leftalpha,
          delta angle=\leftarcsweep,
          radius={\leftradius cm}];
    \draw[geometry arc]
      (0,\matterhalfheight)
      arc[start angle={180-\rightalpha},
          delta angle={-\rightarcsweep},
          radius={\rightradius cm}];

    \draw[dashed separator]
      (\leftcenterx,-\leftradius) --
      (\leftcenterx,\leftradius);
    \draw[dashed separator]
      (\rightcenterx,-\rightradius) --
      (\rightcenterx,\rightradius);

    \draw[matter line]
      (0,-\matterhalfheight) -- (0,\matterhalfheight);
    \node[operator label]
      at (0,{-\matterhalfheight-\operatorlabeloffset}) {$\mathcal O$};
    \node[operator label]
      at (0,{\matterhalfheight+\operatorlabeloffset}) {$\mathcal O$};

    \fill[black] (\leftcenterx,0) circle[radius=\centerdotradius];
    \fill[black] (\rightcenterx,0) circle[radius=\centerdotradius];
    \node[region label] at ({\leftcenterx-\regionlabeloffset},0) {$E$};
    \node[region label] at (0,0) {$M_{\mathcal{O}}$};
    \node[region label] at ({\rightcenterx+\regionlabeloffset},0) {$E$};
  \end{scope}

  \draw[->,line width=0.8pt,line cap=round]
    (2.45,0) -- (3.25,0);

  \begin{scope}[shift={(\sidepaneloffset,0)}]
    \begin{scope}[rotate=90]
      \begin{scope}[xshift=-\cutgap cm]
        \begin{scope}
          \clip
            (-\bulkradius,-\bulkradius) rectangle
            (\leftcenterx,\bulkradius);
          \fill[region fill]
            (0,\matterhalfheight)
            arc[start angle=\leftalpha,
                delta angle=\leftarcsweep,
                radius={\leftradius cm}]
            -- cycle;
          \fill[region fill]
            (0,\matterhalfheight)
            arc[start angle={180-\rightalpha},
                delta angle={-\rightarcsweep},
                radius={\rightradius cm}]
            -- cycle;
          \draw[geometry arc]
            (0,\matterhalfheight)
            arc[start angle=\leftalpha,
                delta angle=\leftarcsweep,
                radius={\leftradius cm}];
          \draw[geometry arc]
            (0,\matterhalfheight)
            arc[start angle={180-\rightalpha},
                delta angle={-\rightarcsweep},
                radius={\rightradius cm}];
        \end{scope}
        \draw[dashed separator]
          (\leftcenterx,-\leftradius) --
          (\leftcenterx,\leftradius);
        \fill[black] (\leftcenterx,0) circle[radius=\centerdotradius];
        \node[region label] at (\topcaplabelx,0) {$E$};
      \end{scope}

      \begin{scope}
        \begin{scope}
          \clip
            (0,\matterhalfheight)
            arc[start angle=\leftalpha,
                delta angle=\leftarcsweep,
                radius={\leftradius cm}]
            -- cycle
            (0,\matterhalfheight)
            arc[start angle={180-\rightalpha},
                delta angle={-\rightarcsweep},
                radius={\rightradius cm}]
            -- cycle;
          \fill[overlap fill]
            (\leftcenterx,-\bulkradius) rectangle
            (\rightcenterx,\bulkradius);
        \end{scope}

        \begin{scope}
          \clip
            (\leftcenterx,-\bulkradius) rectangle
            (\rightcenterx,\bulkradius);
          \draw[geometry arc]
            (0,\matterhalfheight)
            arc[start angle=\leftalpha,
                delta angle=\leftarcsweep,
                radius={\leftradius cm}];
          \draw[geometry arc]
            (0,\matterhalfheight)
            arc[start angle={180-\rightalpha},
                delta angle={-\rightarcsweep},
                radius={\rightradius cm}];
        \end{scope}

        \draw[dashed separator]
          (\leftcenterx,-\leftradius) --
          (\leftcenterx,\leftradius);
        \draw[dashed separator]
          (\rightcenterx,-\rightradius) --
          (\rightcenterx,\rightradius);
        \draw[matter line]
          (0,-\matterhalfheight) -- (0,\matterhalfheight);
        \node[operator label]
          at (0,{-\matterhalfheight-\operatorlabeloffset}) {$\mathcal O$};
        \node[operator label]
          at (0,{\matterhalfheight+\operatorlabeloffset}) {$\mathcal O$};
        \fill[black] (\leftcenterx,0) circle[radius=\centerdotradius];
        \fill[black] (\rightcenterx,0) circle[radius=\centerdotradius];
        \node[region label] at (0,0) {$M_{\mathcal{O}}$};
      \end{scope}

      \begin{scope}[xshift=\cutgap cm]
        \begin{scope}
          \clip
            (\rightcenterx,-\bulkradius) rectangle
            (\bulkradius,\bulkradius);
          \fill[region fill]
            (0,\matterhalfheight)
            arc[start angle=\leftalpha,
                delta angle=\leftarcsweep,
                radius={\leftradius cm}]
            -- cycle;
          \fill[region fill]
            (0,\matterhalfheight)
            arc[start angle={180-\rightalpha},
                delta angle={-\rightarcsweep},
                radius={\rightradius cm}]
            -- cycle;
          \draw[geometry arc]
            (0,\matterhalfheight)
            arc[start angle=\leftalpha,
                delta angle=\leftarcsweep,
                radius={\leftradius cm}];
          \draw[geometry arc]
            (0,\matterhalfheight)
            arc[start angle={180-\rightalpha},
                delta angle={-\rightarcsweep},
                radius={\rightradius cm}];
        \end{scope}
        \draw[dashed separator]
          (\rightcenterx,-\rightradius) --
          (\rightcenterx,\rightradius);
        \fill[black] (\rightcenterx,0) circle[radius=\centerdotradius];
        \node[region label] at (\bottomcaplabelx,0) {$E$};
      \end{scope}
    \end{scope}
  \end{scope}
\end{tikzpicture}%
}
\end{equation}
Here the dashed lines represent geodesic slices that represents the spatial geometry of $|E\rangle$. $M_{\mathcal{O}}$ denotes the bulk geometry in the shaded region, that contains two asymptotic boundaries with operator $\mathcal{O}$ insertions and is enclosed by the two geodesic slices. We understand it as the bulk dual of the matrix element $\langle\mathcal{O}\mathcal{O}\rangle_E$. If we consider changing the matter state along the two geodesic slices, then $M_\mathcal{O}$ describes the matrix elements between $\mathcal{OO}$ and the semiclassical states near $|E\rangle$. It's leading effect is to generate an Euclidean time translation along the horizon \eqref{eqn:Dh}.

Next, let's look at the Penrose diagram of the TFD state, and consider the following “bow-tie” geometry \cite{BahChenMaldacena:2023}:
\begin{equation}\label{boostFig}
  \adjustbox{trim={0pt 0pt {\dimexpr\wd\doubleconedrawing-89.2788bp\relax} 0pt},clip,valign=c}{\usebox{\doubleconedrawing}}
\end{equation}
Here we take the green and red slices to be the same geodesic slices of $|E\rangle$. Unlike the double cone, they are not identified, just like the case of $M_{\mathcal{O}}$. That is saying the bow-tie geometry and $M_{\mathcal{O}}$ geometry should be thought of as a bulk operator. The bow-tie  geometry contains two asymptotic boundaries that represent a two-sided boost evolution $e^{-\i K T}, K=H_R-H_L$, that is labelled by the boost evolution time $T$. Due to unitarity, the bulk action of the bow-tie geometry vanishes. Due to JLMS \cite{Jafferis:2015del}, the bow-tie geometry generates a boost evolution on the bulk matter fields.

Since the spatial slices are geodesic and the geometry is identical, we can glue the bow-tie  geometry and $M_{\mathcal{O}}$, that represents adding boost evolution on the top or the bottom of $M_{\mathcal{O}}$.
For instance, by gluing  $M_{\mathcal{O}}$ and a bow-tie with time evolution $T$, one obtains the wormhole for the square of one point function $|\tr(W e^{-\i H t})|^2|$. To construct an ETH wormhole, we consider starting with $M_V$ that contains $V$ particles, boost evolve the top slice with amount $T$, glue another copy of $M_W$ that contains $W$ particles, and then boost evolve with amount $-T$. All operations do not change the top spatial geometry, that remains to be the same as the bottom geometry, so in the end, we glue the top and bottom spatial slice.

This construction leads to an on-shell bulk geometry with two asymptotic boundaries corresponding to the boundary condition of $|\tr(V(T)W(0))|^2$. This wormhole leads to the non-perturbative contribution \eqref{eqn:microETH}, where  $\langle VV\rangle_E$ and $\langle WW\rangle_E$ comes from the action of $M_{V,W}$.

Let us pause to comment on the relation between wormholes and factorization. Recall that in a finite dimensional quantum mechanical system, the resolution of the identity in the doubled Hilbert space admits two equivalent expressions:
\be
\mathbf{I}=\sum_{i,j}|i\rangle_L\langle i|_L\otimes |j\rangle_R\langle j|_R =\sum_{\rm EPR} |\rm EPR\rangle\langle \rm EPR|.
\ee
In the first expression, the sum manifestly factorizes into the product of identities on $\mathcal{H}_L$ and $\mathcal{H}_R$. In the second, we instead sum over an orthonormal basis of maximally entangled states, which we refer to as EPR states. Each individual term in this sum is nonfactorizing due to entanglement, even though the complete sum is factorizing.

Now consider the squared two-point function \eqref{eqn:2pts}. We are free to insert either resolution of the identity, without affecting factorization. In particular, if we use the second expression, the contributions from boost invariant EPR states give rise to wormhole geometries. The appearance of these wormholes therefore does not, by itself, violate factorization or require an ensemble average. However, if we retain only the contributions from boost-invariant states, the resulting partial sum no longer factorizes.\footnote{The omitted states can be obtained by acting on the boost invariant states with complicated unitary transformations and generally do not admit a simple geometric description.} See also \cite{Saad:2021uzi}.

\section{Quantum corrections to the ETH wormhole}\label{sec:ETHoneloop}

As with the double cone wormhole, the one-loop matter contribution on the ETH wormhole can also be understood as a trace. However, there are now additional bulk operator insertions $\tilde M_{V,W}$ corresponding to the QFT path integral over the $M_{V,W}$ geometry:
\begin{equation}\label{eqn:ETHtrace}
\tr_{\mathcal{H}_{\text{QFT}}} ( e^{\i K T_2 } \tilde M_{W} e^{-\i  K T_1} \tilde M_V ).
\end{equation}
Here we consider the general case where the forward and backward has different amount of time evolutions $T_{1,2}$, that is bigger than the scrambling time $t_V+t_W$ associated with $V$ and $W$.

To calculate this bulk trace, we will use the approximation that $\tilde M_{V,W}$ generates a small Euclidean time translation at the horizon:
\begin{equation}\label{eqn:M}
\tilde M_{V,W}\approx e^{-D_{V,W} H},
\end{equation}
where $D_{V,W}$ are the distances $D_h$ \eqref{eqn:Dh} with mass given by the $V$ or $W$ particle. $H$ is an approximate symmetry in the near-horizon region and satisfies an approximate Poincar\'e algebra with $K$ \cite{ChenIvoMaldacena:2024}:
\be\label{eqn:Poincare}
[ K, H]= \i P, ~~~[ K,P]=\i H,~~~P=P^+-P^-,~~~H=P^++P^-.
\ee
where we have defined the null momenta $P^{\pm}$. A little algebra gives, for $t\gg  t_{V,W}\equiv \log{1\over D_{V,W}}$:
\be
 e^{\i K t }\tilde M_{W} e^{-\i  K t}\approx e^{- D_W e^t P^-};~~~ e^{-\i  K t }\tilde M_{V} e^{\i  K t}\approx e^{- D_V e^t P^+}.
\ee
This means for $T_{1,2}\gg t_V+t_W$, we can approximate the two $\tilde M_{V,W}$ operators using the $P^{\pm}$ operators:
\be\label{eqn:traceP}
\eqref{eqn:ETHtrace}\approx \tr_{\mathcal{H}_{\text{QFT}}} (e^{\i K T_2} e^{- D_W P^-} e^{-\i K T_1} e^{- D_V P^+}).
\ee
In the rest of the appendix, we will focus on computing this trace, within the sector of the Hilbert space that corresponds to single particle excitations.\footnote{By taking into account of boson or fermion statistics, one can extend the answer to the full fock space $\mathcal{H}_{\text{QFT}}$ in the case of a free theory.}

We will work in a single particle Hilbert space, and introduce the following  three different bases $\lbrace |\omega\rangle, |p^{\pm}\rangle \rbrace$:
\be
K|\omega\rangle= \omega|\omega\rangle, ~~~\omega\in \mathbb{R};\quad P^+ |p^+\rangle=p^+|p^+\rangle,~~~p^+>0;\quad P^- |p^-\rangle=p^-|p^-\rangle,~~~p^->0,
\ee
where all are delta function normalized with respect to the KG inner product. Their overlaps are:
\be
\langle p^-| \omega\rangle=  {(p^-)^{\i \omega}\over \sqrt{2\pi p^-}},~~~\langle p^+|\omega\rangle=  S(\omega) {(p^+)^{-\i \omega}\over \sqrt{2\pi p^+}}.
\ee
Here, the first equation defines the normalization of $|\omega\rangle$, and the phase $S(\omega)$ in the second equation is defined up to a phase that depends only on $p^+$. Later we will show that the zeros and poles of $S(\omega)$ are given by the quasinormal frequencies and anti-quasinormal frequencies of the system.
For a massive scalar in AdS$_2$ with conformal dimension $\Delta$, $S(\omega)=4^{-\i \omega}{\Gamma(\Delta+\i \omega)\over \Gamma(\Delta-\i \omega)}$.\footnote{Of course, in this case we can directly calculate \eqref{eqn:elltr},  the result will agree with the general answer \eqref{eqn:omegaintegral}.}
In these basis, we have
\be
\begin{split}
\int_0^{\infty} \d p^- \langle \omega_2 |p^-\rangle e^{-D_W p^-}\langle p^-|\omega_1\rangle &={ e^{-\i \omega_{12}\log D_W }\over 2\pi}  \Gamma(\i \omega_{12}+0^+),\\
\int_0^{\infty} \d p^+\langle \omega_1 |p^+\rangle e^{-D_V p^+}\langle p^+|\omega_2\rangle &={ e^{-\i \omega_{12}\log D_V }\over 2\pi}  \Gamma(\i \omega_{12}+0^+) S(\omega_2) S^{-1}(\omega_1).
\end{split}
\ee
This leads to a single particle contribution to \eqref{eqn:traceP}:\footnote{If $T_{1,2}$ have negative imaginary part, we can smear the real part of $T_{1,2}$ to make the integral convergent.}
\be\label{eqn:omegaintegral}
\iint {\d \omega_1 \d\omega_2\over 4\pi^2} \Gamma^2(\i \omega_{12}+ 0^+) S(\omega_2) S^{-1}(\omega_1) e^{\i \omega_2( T_2-t_V-t_W)-\i \omega_1(T_1-t_V-t_W)}.
\ee
The $S(\omega_2) S^{-1}(\omega_1) $ factor leads to poles of $\omega_1$ at the quasinormal frequencies and poles of $\omega_2$ at the anti-quasinormal frequencies. At late time we can first deform $\omega_1$ to the lower half plane to pick up the quasinormal frequencies, and then deform $\omega_2$ to the upper half plane to pick up the anti-quasinormal frequencies. Both decays exponentially with effective time $T_{1,2}-t_V-t_W$, that leads to:
\be\label{eqn:ETHQNM}
\eqref{eqn:omegaintegral}= \sum_{\omega_{\text{QNM}}, \bar\omega_{\text{QNM}}} c_{\omega_{\text{QNM}}, \bar \omega_{\text{QNM}}} e^{-\i (T_1-t_V-t_W) \omega_{\text{QNM}}+\i (T_2-t_V-t_W) \bar \omega_{\text{QNM}}},
\ee
where $\omega_{\text{QNM}}$ denotes the quasinormal frequencies and $\bar\omega_{\text{QNM}}$ denotes the anti-quasinormal frequencies, and $c_{\omega_{\text{QNM}}, \bar \omega_{\text{QNM}}}$ comes form the residues.

Now, let's explain the relation of $S(\omega)$ and (anti-)quasinormal frequencies. We will work out an example of a generic scalar field $\phi$. At the null horizon, we have:
\be
\langle X^-|p^+\rangle=\langle \Omega| \phi(0, X^-)|p^+\rangle= { e^{-\i p^+ X^-}\over \sqrt{2\pi p^+}},~~~\langle X^+|p^-\rangle=\langle \Omega|\phi(X^+,0)|p^-\rangle= { e^{-\i p^- X^+}\over \sqrt{2\pi p^-}}.
\ee
where $|\Omega\rangle$ is the Hartle-Hawking vacuum and  $X^{\pm}$ are the null coordinates.
To work out the phase $S(\omega)$, we can examine the near horizon behavior of $|\omega\rangle$:\footnote{The $\i 0^+$ prescription comes from the requirement that the wavefunction $\langle \Omega| \phi(T-\i \tau,X)|\Psi\rangle$ should be analytic in the region $\tau>0$, where $X^{\pm}=T\pm X$ and $T, X$ is the Minkowski spacetime variables at the horizon.}
\be
\phi_{\omega}(X^+,X^-)=\langle \Omega|\phi(X^+,X^-)|\omega\rangle=a_{\omega} (-X^-+ \i 0^+)^{\i \omega}+b_{\omega}(X^+-\i 0^+)^{-\i \omega}, 
\ee
To get $S(\omega)$, we can calculate the inner products $\langle p^+|\omega\rangle$ at the null horizon $X^+=0$ and $\langle p^-|\omega\rangle$ at the null horizon $X^-=0$ respectively. That leads to:
\be
S(\omega)=-{a_{\omega}\over b_{\omega}} {\Gamma(1+\i\omega)\over \Gamma(1-\i\omega)}.
\ee
This gives the basic relation between $S(\omega)$ and the (anti-)quasinormal frequencies from the zeros of  $a_{\omega}, b_{\omega}$.\footnote{To show that $S(\omega)$ is a phase at real $\omega$, we can use equation $|a_{\omega}|^2=|b_{\omega}|^2$, which comes from the condition that no flux leaks to the asymptotic boundary. }

Notice that at first sight, one might also conclude that there could be additional contributions from the ${\Gamma(1+\i\omega)\over \Gamma(1-\i\omega)}$ factor, but in general those will be cancelled against simple poles of  $a_{\omega}$ and $b_{\omega}$ at $\omega=-\i n$ and $\omega=\i n$ with $ n\in \mathbb{N}$ under analytic continuation of $\omega$.\footnote{Such poles come from the fact that at these values the powers of the two independent solutions of the radial equation becomes integer separated. As an example, near $\omega=\i n$, the radial dependence of the wavefunction becomes:
\be
\phi_{\omega}\sim a_{\omega} (\rho^{\i \omega}+\# \rho^{\i \omega+2}+...+{c\over {n+\i \omega}}\rho^{2n+\i \omega})+b_{\omega} \rho^{-\i\omega}+...
\ee
where we used the radial equation:
\be
(\rho\partial_{\rho}\rho\partial_{\rho}+\omega^2)\phi_{\omega}=U(\rho^2)\phi_{\omega}.
\ee
If $c\neq 0$, $b_{\omega}$ should have the same ${1\over n+\i \omega}$ pole to cancel the divergence (and result to a logarithmic term) such that the wavefunction remains normalizable. If $c=0$, it is an anti-quasinormal frequency. }

The effective time scale $T-t_V-t_W$ indicates that it takes twice the scrambling time longer for the ETH wormhole to be stable, compared with the double cone. The emergence of this scrambling time scale can be understood from boundary quantum mechanics. Let's consider the Schwinger-Kledysh contour for the square of two point function, near the operator pair insertions, we have a OTOC type contour (see the shaded region below):
\begin{equation}\label{SKcontfig}
  \adjustbox{scale=.75,valign=c}{%
\begin{tikzpicture}[
    x=1bp,y=1bp,line width=.4pt,
    every node/.style={font=\fontsize{9}{11}\selectfont,inner sep=0pt,outer sep=0pt,anchor=base}
  ]
  \path[use as bounding box] (0,0) rectangle (238.861,193.511);

  \foreach \leftEdge/\wTime/\vTime in {
      21.611/t_1/t_2,81.139/t_1/t_2,165.896/t/0,193.108/t/0}{
    \begin{scope}[shift={(\leftEdge,0)}]
      \fill[black!14] (0,61.587) -- (0,44.012)
        arc[start angle=180,end angle=360,x radius=6.803bp,y radius=5.102bp]
        -- (13.606,61.587) -- cycle;
      \draw (0,168.738) -- (0,44.012);
      \draw (0,44.012)
        arc[start angle=180,end angle=360,x radius=6.803bp,y radius=5.102bp];
      \draw (13.606,44.012) -- (13.606,168.738);
      \foreach \branch/\direction in {0/-1,13.606/1}{
        \begin{scope}[shift={(\branch,106.375)},yscale=\direction]
          \filldraw[line join=miter] (0,1.8504) -- (-1.4087,-2.4665)
            -- (0,-1.0498) -- (1.4087,-2.4665) -- cycle;
        \end{scope}
      }
      \fill (0,168.738) circle[radius=2.2545bp]
        (13.606,44.012) circle[radius=2.2545bp];
      \node at (0,177.488) {$W(\wTime)$};
      \node at (13.606,30.780) {$V(\vTime)$};
    \end{scope}
  }
  \foreach \leftEdge in {21.611,81.139,179.502}{
    \draw (\leftEdge,168.738)
      arc[start angle=180,end angle=0,x radius=6.803bp,y radius=5.102bp];
  }
  \node[anchor=base west] at (29.171,11.540)
    {$\langle W(t_1)V(t_2)\rangle^2$};
  \node[anchor=base west] at (143.046,12.008)
    {$\langle W(t)V(0)W(t)V(0)\rangle$};
\end{tikzpicture}%
}
\end{equation}
As in OTOC, the presence of an operator pair in the past/future excites a forward/backward scramblon mode \cite{Stanford:2021bhl, Gu:2021xaj} that destroy the correlation between the timefolds, and prevent the cancellation between their time evolutions, after a scrambling time.

\section{Numerical tests in the SYK model}\label{app:syk-numerics}
This appendix provides qualitative numerical support for the time scales discussed in Section~\ref{sec:time-scales} using the SYK model for the spectral form factor, squared two-point function, and mean two-point function. We acknowledge AI \cite{AI} for helping generate these results.

\begin{figure}[t]
\centering
\includegraphics[width=\linewidth]{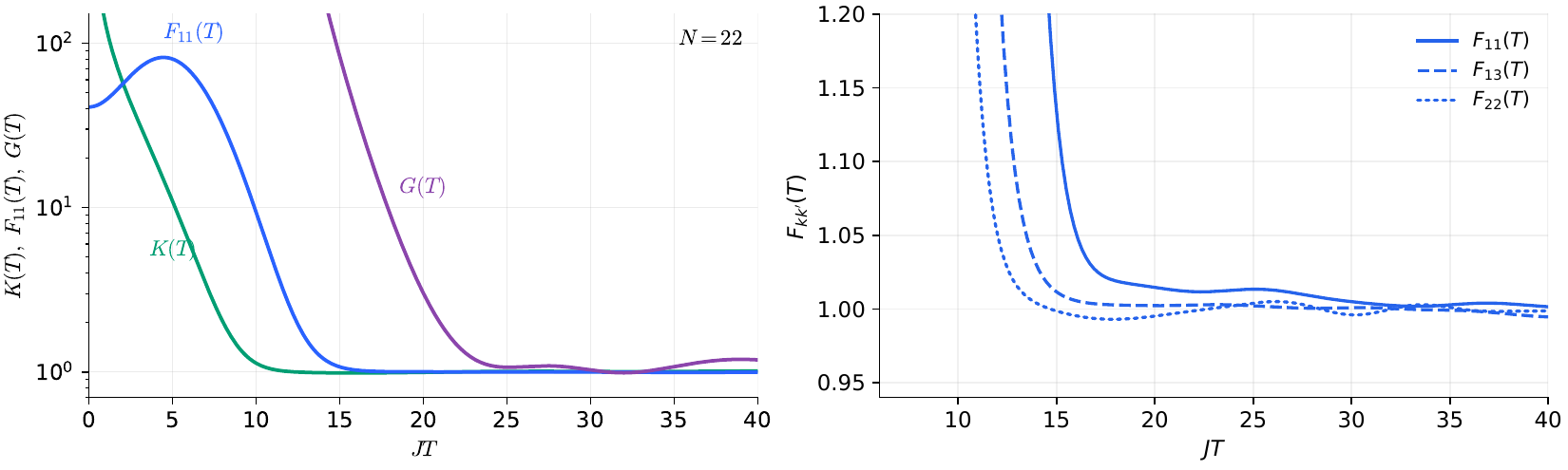}
\caption{The left panel ($N=22$, 24,000 samples for $K, F_{11}$, 120,000 samples for $G$) shows the approach to late-time universality of normalized versions of the spectral form factor, two point function, and two point function squared. The spectral form factor first approaches to universality, followed by the two point function squared, and finally the two point function. The difference between $F$ and $G$ could be related to the $c$ cycles \eqref{eqn:latetimeccycle}.  The right panel ($N=24$, 10,000 samples) shows the normalized squared two-point functions $F_{11}(T)$, $F_{13}(T)$, and $F_{22}(T)$. Here, the subscripts count the number of Majoranas in each operator insertion. With more Majoranas, the scrambling time sum $t_W + t_V$ is shorter, so the approach to unversality is faster.}
\label{fig:syk-combined}
\end{figure}

We study the SYK model, built out of Majorana fermions with $\{\psi_i,\psi_j\}=\delta_{ij}$. We use
\begin{equation}
H=\sum_{i<j<k<l}J_{ijkl}\psi_i\psi_j\psi_k\psi_l,\qquad
s(E)=e^{-E^2/{2\Delta^2}},\qquad \Delta=0.5\sigma_E.
\end{equation}
$J_{ijkl}$ have zero mean and variance $3!J^2/N^3$, and $\sigma_E^2=2^{-N/2}\overline{\Tr H^2}=\binom{N}{4}3!J^2/(16N^3)$. The Gaussian filter $s(E)$ selects an energy window around $E=0$. In figure \ref{fig:syk-combined}, we plot versions of the spectral form factor, two point function, and two point function squared, normalized in such a way that they should approach one in the late time universal regime:
\begin{align}
K(T)
&=\frac{\displaystyle\left(
\overline{\left|\Tr_+[s(H)e^{-iHT}]\right|^2}
-\left|\overline{\Tr_+[s(H)e^{-iHT}]}\right|^2\right)}
{\displaystyle\int dE\,s^2(E)\min\!\left\{\frac{|T|}{2\pi},\rho_+(E)\right\}},
\label{eq:plotted-sff}\\[5pt]
G(T)
&=\frac{\overline{
\Tr_+[s(H)O(T)s(H)O]}}
{a+bT
\text{ fit to numerator for $40<JT<200$}},
\label{eq:plotted-bosonic-two-point}\\[5pt]
F_{11}(T)
&=\frac{\overline{\left|\Tr[s(H)\psi_i(T)s(H)\psi_j]\right|^2}}
{T\to \infty \text{ limit of numerator}}.
\label{eq:plotted-square}
\end{align}
The overbar denotes the ensemble average over Hamiltonians, together with 6 different choices of operator insertions for $G$ and $F$. In Eq.~\eqref{eq:plotted-sff}, $\Tr_+$ is the trace over states with even fermion number, and $\rho_+(E)$ is its smoothed ensemble density of states. In Eq.~\eqref{eq:plotted-bosonic-two-point}, we normalized by dividing by a linear fit over $40\leq JT\leq200$.  Due to the discrete symmetries in SYK, there could exist additional crosscap and reflected-handle-disk contributions to the late time two-point function, with $N\bmod8$ dependence~\cite{Yan:2022nod}.  One way to isolate out the handle-disk contribution is to focus on the case of $N=2,6~ \text{mod} ~8$,
and to consider the bosonic correlators in \eqref{eq:plotted-bosonic-two-point} with $O=i\psi_i\psi_j$ in the $+$ sector. We include a constant to fit the contribution of short $s$ cycles.

We also compared the late time squared two-point function with the contribution from insertion of entangled states in the doubled Hilbert-space trace in Eq.~\eqref{eqn:2pts}.
In SYK, fermion parity leads to two families of double trumpets from sum over spin structures when a fermion is moved between the two boundaries \cite{Stanford:2019vob}. This comes from the existence of two families of TFD states $|E,t,\pm\rangle$, related by inserting $(-1)^F$ on one side. We use the corresponding continuum projector\footnote{$|E,t,+\rangle={1\over ( 2\pi \delta^2)^{1\over 4}\rho(E)^{1\over 2}}| e^{-{(E-H)^2\over 4\delta^2}-\i H t}\rangle, |E,t,-\rangle=(-1)^F{1\over ( 2\pi \delta^2)^{1\over 4}\rho(E)^{1\over 2}}| e^{-{(E-H)^2\over 4\delta^2}-\i H t}\rangle.$ In numerics, the Gaussian energy packets have width $0.05\sigma_E$; the relative time is integrated over $J|t|\leq100$. }
\be\label{eqn:Pi0}
\Pi_0=\int\frac{\d E\,\d t}{2\pi}
\left(|E,t,+\rangle\langle E,t,+|+|E,t,-\rangle\langle E,t,-|\right).
\ee
The contribution from insertion of $\Pi_0$ in the forward Schwinger-Kledysh contour (as in \eqref{SKcontfig}) reproduces the leading plateau scale closely, with about $0.4\%$ error.

\section{No go result by AI}\label{appNoGo}
In this appendix, we explain an AI proof \cite{AI} that the properties in section \ref{sub:other_attempts} are mutually incompatible in JT gravity. The basic idea of the argument is to show that a Cauchy-Schwarz inequality that can be deduced from these properties is violated by explicit JT formulas. In the Cauchy-Schwarz inequality, two states will be used. These states are defined as thermofield double states that have been filtered so that the geodesic homotopic to the boundary interval takes values in one of the two subsets of the real line sketched below:
\begin{equation}
\begin{tikzpicture}[font=\small, selected/.style={fill=gray!45}]
  \begin{scope}[x=.77cm,y=1cm]
    \foreach \k in {0,2,4}
      \fill[selected] (\k,0) rectangle ++(1,.55);
    \draw (0,0) rectangle (6,.55);
    \foreach \k in {1,...,5} \draw (\k,0) -- ++(0,.55);
    \foreach \k in {0,2,4} {
      \node at (\k+.5,.275) {$L_1$};
      \node at (\k+1.5,.275) {$L_2$};
    }
    \draw[-{Stealth}] (0,-.18) -- (6.45,-.18) node[right] {$\ell$};
  \end{scope}
\end{tikzpicture}
\end{equation}
We will later consider a limit in which the bins become narrow. These states resemble each other for most purposes, but they are orthogonal on the disk topology.

To state it more precisely, let $f_1,f_2$ be asymptotic boundary conditions that would lead, on the disk topology, to the wave functions $1_{\ell\in L_1}\Psi_{\beta/2}(\ell)$ and $1_{\ell \in L_2}\Psi_{\beta/2}(\ell)$, with $\Psi$ the Hartle-Hawking wave function as in
\eqref{eq:HHwavefunction}. 

Now, the setup of section \ref{sub:other_attempts} is that we assume some geometrical prescription valid for any topology, which defines a length $\ell$ (or probability distribution over lengths) for each configuration in the path integral. As before, we will let $\Pi_i = \Pi_{L_i}$ be step function path integral insertions that require this length to belong to the subset $L_i$. Because $L_1,L_2$ are complementary subsets, we have that $(f|\Pi_1|h)+(f|\Pi_2|h)=(f|h)$. Positivity of both forms implies $0\leq(h|\Pi_i|h)\leq(h|h)$. 

Let $z=Z(\beta)-\langle Z(\beta)\rangle$ insert an extra asymptotic circle of circumference $\beta$ with its vacuum expectation subtracted. Using commutativity with the $\alpha$ parameters, we have
\begin{equation}
 (f_2|zf_1)
 =(f_2|\Pi_1|zf_1)+\overline{(f_1|\Pi_2|zf_2)}.
\end{equation}
Cauchy--Schwarz for each positive form gives
\begin{align}
 \big|(f_2|zf_1)\big|
 &\leq \sqrt{(f_2|\Pi_1|f_2)\,(zf_1|\Pi_1|zf_1)}
       +\sqrt{(f_1|\Pi_2|f_1)\,(zf_2|\Pi_2|zf_2)} \notag\\
 &\leq \sqrt{(f_2|\Pi_1|f_2)\,(zf_1|zf_1)}
       +\sqrt{(f_1|\Pi_2|f_1)\,(zf_2|zf_2)} .
 \label{eq:nogo-cs}
\end{align}

To find a contradiction with this inequality, let's start by analyzing the terms on the RHS. First, note that both $(f_2|\Pi_1|f_2)$ and $(f_1|\Pi_2|f_1)$ vanish on the disk topology, so the leading contribution comes from the handle disk. The integral over the Schwarzian boundary fluctuations and the moduli space of the handle disk is a positive integral, so removing the restriction from the $\Pi_i$ operator can only increase the answer:
\begin{equation}
(f_2|\Pi_1|f_2) \le (f_2|f_2)_{g = 1}, \hspace{20pt} (f_1|\Pi_2|f_1) \le (f_1|f_1)_{g = 1}
\end{equation}
where the subscript refers to genus one. Next, $(zf_1|zf_1) \approx (z|z)(f_1|f_1) \approx Z_{g=0}(\beta,\beta)(f_1|f_1)$, in terms of the genus zero cylinder amplitude. So, the inequality becomes
\begin{equation}
|(f_2|z f_1)| \le \sqrt{Z_{g=0}(\beta,\beta)}\left[\sqrt{(f_1|f_1)(f_2|f_2)_{g = 1}}+\sqrt{(f_2|f_2)(f_1|f_1)_{g = 1}}\right].
\end{equation}

What remains is to compute everything using JT gravity formulas. We will make the approximation that the bins associated to $L_1,L_2$ are very fine. Then the terms on the RHS are
\begin{equation}
(f_1|f_1) = (f_2|f_2) = \frac{1}{2}Z_{g = 0}(\beta), \hspace{20pt} (f_1|f_1)_{g = 1}=(f_2|f_2)_{g = 1} = \frac{1}{4}Z_{g = 1}(\beta).
\end{equation}
The $Z_g(\beta)$ on the RHS are the JT gravity partition functions. The $1/2$ in the first expression is becuase in the disk inner product there is a single integral over $\ell$ to restrict to the bins associated to $L_1$ or $L_2$. The $1/4$ in the second expression is because on the handle disk the bra and ket length variables are integrated independently. Similarly, the term on the LHS is 
\begin{equation}
(f_2|z f_1) = \frac{1}{4}Z_{g = 0}(\beta,\beta).
\end{equation}
Plugging all of these in, we find the inequality
\begin{equation}
\frac{1}{4}Z_{g = 0}(\beta,\beta) \le 2\cdot \sqrt{Z_{g = 0}(\beta,\beta)}\cdot \sqrt{\frac{1}{2}Z_{g=0}(\beta)\cdot \frac{1}{4}Z_{g = 1}(\beta)}.
\end{equation}
The JT answers are
\begin{align}
Z_{g = 0}(\beta) = e^{S_0}\frac{e^{\pi^2/\beta}}{4\sqrt{\pi}\beta^{3/2}}, \hspace{20pt}
Z_{g = 1}(\beta) = e^{-S_0}\frac{\sqrt{\beta}(\beta + \pi^2)}{12\sqrt{\pi}}, \hspace{20pt}
Z_{g = 0}(\beta,\beta)= \frac{1}{4\pi}
\end{align}
and one finds that the inequality is violated by a factor of $\sqrt{2/3}$ for large $\beta$.

\bibliography{references}

@article{Saad:2021uzi,
    author = "Saad, Phil and Shenker, Stephen H. and Yao, Shunyu",
    title = "{Comments on wormholes and factorization}",
    eprint = "2107.13130",
    archivePrefix = "arXiv",
    primaryClass = "hep-th",
    doi = "10.1007/JHEP10(2024)076",
    journal = "JHEP",
    volume = "10",
    pages = "076",
    year = "2024"
}

@article{Maldacena:2013xja,
    author = "Maldacena, Juan and Susskind, Leonard",
    title = "{Cool horizons for entangled black holes}",
    eprint = "1306.0533",
    archivePrefix = "arXiv",
    primaryClass = "hep-th",
    doi = "10.1002/prop.201300020",
    journal = "Fortsch. Phys.",
    volume = "61",
    pages = "781--811",
    year = "2013"
}

@article{Deutsch1991,
  author  = {Deutsch, J. M.},
  title   = {Quantum Statistical Mechanics in a Closed System},
  journal = {Physical Review A},
  volume  = {43},
  pages   = {2046--2049},
  year    = {1991},
  doi     = {10.1103/PhysRevA.43.2046}
}

@article{Srednicki1994,
  author  = {Srednicki, Mark},
  title   = {Chaos and Quantum Thermalization},
  journal = {Physical Review E},
  volume  = {50},
  pages   = {888--901},
  year    = {1994},
  doi     = {10.1103/PhysRevE.50.888},
  eprint  = {cond-mat/9403051},
  archivePrefix = {arXiv}
}

@article{Stanford:2019vob,
    author = "Stanford, Douglas and Witten, Edward",
    title = "{JT gravity and the ensembles of random matrix theory}",
    eprint = "1907.03363",
    archivePrefix = "arXiv",
    primaryClass = "hep-th",
    doi = "10.4310/ATMP.2020.v24.n6.a4",
    journal = "Adv. Theor. Math. Phys.",
    volume = "24",
    number = "6",
    pages = "1475--1680",
    year = "2020"
}

@article{Pappalardi:2022aaz,
    author = "Pappalardi, Silvia and Foini, Laura and Kurchan, Jorge",
    title = "{Eigenstate Thermalization Hypothesis and Free Probability}",
    eprint = "2204.11679",
    archivePrefix = "arXiv",
    primaryClass = "cond-mat.stat-mech",
    doi = "10.1103/PhysRevLett.129.170603",
    journal = "Phys. Rev. Lett.",
    volume = "129",
    number = "17",
    pages = "170603",
    year = "2022"
}

@article{Foini:2018sdb,
    author = "Foini, Laura and Kurchan, Jorge",
    title = "{Eigenstate thermalization hypothesis and out of time order correlators}",
    eprint = "1803.10658",
    archivePrefix = "arXiv",
    primaryClass = "cond-mat.stat-mech",
    doi = "10.1103/PhysRevE.99.042139",
    journal = "Phys. Rev. E",
    volume = "99",
    number = "4",
    pages = "042139",
    year = "2019"
}

@article{srednicki1999approach,
  title={The approach to thermal equilibrium in quantized chaotic systems},
  author={Srednicki, Mark},
  journal={Journal of Physics A: Mathematical and General},
  volume={32},
  number={7},
  pages={1163--1175},
  year={1999}
}

@article{Hsin:2020mfa,
    author = "Hsin, Po-Shen and Iliesiu, Luca V. and Yang, Zhenbin",
    title = "{A violation of global symmetries from replica wormholes and the fate of black hole remnants}",
    eprint = "2011.09444",
    archivePrefix = "arXiv",
    primaryClass = "hep-th",
    reportNumber = "CALT-TH-2020-051",
    doi = "10.1088/1361-6382/ac2134",
    journal = "Class. Quant. Grav.",
    volume = "38",
    number = "19",
    pages = "194004",
    year = "2021"
}

@article{Chandra:2022bqq,
    author = "Chandra, Jeevan and Collier, Scott and Hartman, Thomas and Maloney, Alexander",
    title = "{Semiclassical 3D gravity as an average of large-c CFTs}",
    eprint = "2203.06511",
    archivePrefix = "arXiv",
    primaryClass = "hep-th",
    doi = "10.1007/JHEP12(2022)069",
    journal = "JHEP",
    volume = "12",
    pages = "069",
    year = "2022"
}

@article{Stanford:2021bhl,
    author = "Stanford, Douglas and Yang, Zhenbin and Yao, Shunyu",
    title = "{Subleading Weingartens}",
    eprint = "2107.10252",
    archivePrefix = "arXiv",
    primaryClass = "hep-th",
    doi = "10.1007/JHEP02(2022)200",
    journal = "JHEP",
    volume = "02",
    pages = "200",
    year = "2022"
}

@article{Jafferis:2015del,
    author = "Jafferis, Daniel L. and Lewkowycz, Aitor and Maldacena, Juan and Suh, S. Josephine",
    title = "{Relative entropy equals bulk relative entropy}",
    eprint = "1512.06431",
    archivePrefix = "arXiv",
    primaryClass = "hep-th",
    reportNumber = "NSF-KITP-15-162, NSF-KITP-15-162",
    doi = "10.1007/JHEP06(2016)004",
    journal = "JHEP",
    volume = "06",
    pages = "004",
    year = "2016"
}

@misc{AI,
    author = "{GPT-6 and GPT-6.2 Astra}",
    year = "2026"
}

@misc{miyaji,
    author = "{Masamichi Miyaji, Kotaro Shinmyo, Shunta Takahashi and Yusuke Taki}",
    note = "Topology Change and Black Hole Interior Volume
in Penington-Witten Gauge, 2026/12"

}

@misc{ou,
    author = "{Manqian Ou}",
    note = "To appear, 2026/12"

}

@article{Altland:2021rqn,
    author = "Altland, Alexander and Bagrets, Dmitry and Nayak, Pranjal and Sonner, Julian and Vielma, Manuel",
    title = "{From operator statistics to wormholes}",
    eprint = "2105.12129",
    archivePrefix = "arXiv",
    primaryClass = "hep-th",
    doi = "10.1103/PhysRevResearch.3.033259",
    journal = "Phys. Rev. Res.",
    volume = "3",
    number = "3",
    pages = "033259",
    year = "2021"
}

@article{Chen:2020ojn,
    author = "Chen, Yiming and Lin, Henry W.",
    title = "{Signatures of global symmetry violation in relative entropies and replica wormholes}",
    eprint = "2011.06005",
    archivePrefix = "arXiv",
    primaryClass = "hep-th",
    doi = "10.1007/JHEP03(2021)040",
    journal = "JHEP",
    volume = "03",
    pages = "040",
    year = "2021"
}

@article{deBoer:2024mqg,
    author = "de Boer, Jan and Liska, Diego and Post, Boris",
    title = "{Multiboundary wormholes and OPE statistics}",
    eprint = "2405.13111",
    archivePrefix = "arXiv",
    primaryClass = "hep-th",
    doi = "10.1007/JHEP10(2024)207",
    journal = "JHEP",
    volume = "10",
    pages = "207",
    year = "2024"
}

@article{Wang:2021mtp,
    author = "Wang, Jiaozi and Lamann, Mats H. and Richter, Jonas and Steinigeweg, Robin and Dymarsky, Anatoly and Gemmer, Jochen",
    title = "{Eigenstate Thermalization Hypothesis and Its Deviations from Random-Matrix Theory beyond the Thermalization Time}",
    eprint = "2110.04085",
    archivePrefix = "arXiv",
    primaryClass = "cond-mat.stat-mech",
    doi = "10.1103/PhysRevLett.128.180601",
    journal = "Phys. Rev. Lett.",
    volume = "128",
    number = "18",
    pages = "180601",
    year = "2022"
}

@article{Jafferis:2022uhu,
    author = "Jafferis, Daniel Louis and Kolchmeyer, David K. and Mukhametzhanov, Baur and Sonner, Julian",
    title = "{Matrix Models for Eigenstate Thermalization}",
    eprint = "2209.02130",
    archivePrefix = "arXiv",
    primaryClass = "hep-th",
    doi = "10.1103/PhysRevX.13.031033",
    journal = "Phys. Rev. X",
    volume = "13",
    number = "3",
    pages = "031033",
    year = "2023"
}

@article{Jafferis:2022wez,
    author = "Jafferis, Daniel Louis and Kolchmeyer, David K. and Mukhametzhanov, Baur and Sonner, Julian",
    title = "{Jackiw-Teitelboim gravity with matter, generalized eigenstate thermalization hypothesis, and random matrices}",
    eprint = "2209.02131",
    archivePrefix = "arXiv",
    primaryClass = "hep-th",
    doi = "10.1103/PhysRevD.108.066015",
    journal = "Phys. Rev. D",
    volume = "108",
    number = "6",
    pages = "066015",
    year = "2023"
}

@article{Abdalla:2026epp,
    author = "Abdalla, Ahmed I. and Di Ubaldo, Gabriele and Tabor, Elisa",
    title = "{The Multi-trace Eigenstate Thermalization Hypothesis}",
    eprint = "2611.00197",
    archivePrefix = "arXiv",
    primaryClass = "hep-th",
    month = "10",
    year = "2026"
}

@article{Dymarsky:2018ccu,
    author = "Dymarsky, Anatoly",
    title = "{Bound on Eigenstate Thermalization from Transport}",
    eprint = "1804.08626",
    archivePrefix = "arXiv",
    primaryClass = "cond-mat.stat-mech",
    doi = "10.1103/PhysRevLett.128.190601",
    journal = "Phys. Rev. Lett.",
    volume = "128",
    number = "19",
    pages = "190601",
    year = "2022"
}

@article{Marolf:2020xie,
    author = "Marolf, Donald and Maxfield, Henry",
    title = "{Transcending the ensemble: baby universes, spacetime wormholes, and the order and disorder of black hole information}",
    eprint = "2002.08950",
    archivePrefix = "arXiv",
    primaryClass = "hep-th",
    doi = "10.1007/JHEP08(2020)044",
    journal = "JHEP",
    volume = "08",
    pages = "044",
    year = "2020"
}

@article{Marolf:2012xe,
    author = "Marolf, Donald and Wall, Aron C.",
    title = "{Eternal Black Holes and Superselection in AdS/CFT}",
    eprint = "1210.3590",
    archivePrefix = "arXiv",
    primaryClass = "hep-th",
    doi = "10.1088/0264-9381/30/2/025001",
    journal = "Class. Quant. Grav.",
    volume = "30",
    pages = "025001",
    year = "2013"
}

@article{Yan:2022nod,
    author = "Yan, Cynthia",
    title = "{Crosscap contribution to late-time two-point correlators}",
    eprint = "2203.14436",
    archivePrefix = "arXiv",
    primaryClass = "hep-th",
    doi = "10.1007/JHEP12(2023)051",
    journal = "JHEP",
    volume = "12",
    pages = "051",
    year = "2023"
}

@article{Yang:2018gdb,
    author = "Yang, Zhenbin",
    title = "{The Quantum Gravity Dynamics of Near Extremal Black Holes}",
    eprint = "1809.08647",
    archivePrefix = "arXiv",
    primaryClass = "hep-th",
    doi = "10.1007/JHEP05(2019)205",
    journal = "JHEP",
    volume = "05",
    pages = "205",
    year = "2019"
}

@article{Shenker:2013yza,
    author = "Shenker, Stephen H. and Stanford, Douglas",
    title = "{Multiple Shocks}",
    eprint = "1312.3296",
    archivePrefix = "arXiv",
    primaryClass = "hep-th",
    reportNumber = "SU-ITP-13-24",
    doi = "10.1007/JHEP12(2014)046",
    journal = "JHEP",
    volume = "12",
    pages = "046",
    year = "2014"
}

@article{Iliesiu:2021ari,
    author = "Iliesiu, Luca V. and Mezei, M{\'a}rk and S{\'a}rosi, G{\'a}bor",
    title = "{The volume of the black hole interior at late times}",
    eprint = "2107.06286",
    archivePrefix = "arXiv",
    primaryClass = "hep-th",
    reportNumber = "CERN-TH-2021-102",
    doi = "10.1007/JHEP07(2022)073",
    journal = "JHEP",
    volume = "07",
    pages = "073",
    year = "2022"
}

@article{Penington:2023dql,
    author = "Penington, Geoff and Witten, Edward",
    title = "{Algebras and States in JT Gravity}",
    eprint = "2301.07257",
    archivePrefix = "arXiv",
    primaryClass = "hep-th",
    month = "1",
    year = "2023"
}

@article{Zolfi:2025ieu,
    author = "Zolfi, Hamed and Alishahiha, Mohsen",
    title = "{On JT gravity path integrals and the tunneling process}",
    eprint = "2502.14448",
    archivePrefix = "arXiv",
    primaryClass = "hep-th",
    doi = "10.1007/JHEP07(2025)091",
    journal = "JHEP",
    volume = "07",
    pages = "091",
    year = "2025"
}

@article{Cui:2024ibh,
    author = "Cui, Chuanxin and Rozali, Moshe",
    title = "{Comments on firewalls in JT gravity with matter}",
    eprint = "2412.11012",
    archivePrefix = "arXiv",
    primaryClass = "hep-th",
    doi = "10.1007/JHEP03(2025)104",
    journal = "JHEP",
    volume = "03",
    pages = "104",
    year = "2025"
}

@article{Blommaert:2024ftn,
    author = "Blommaert, Andreas and Chen, Chang-Han and Nomura, Yasunori",
    title = "{Firewalls at exponentially late times}",
    eprint = "2403.07049",
    archivePrefix = "arXiv",
    primaryClass = "hep-th",
    reportNumber = "RIKEN-iTHEMS-Report-24",
    doi = "10.1007/JHEP10(2024)131",
    journal = "JHEP",
    volume = "10",
    pages = "131",
    year = "2024"
}

@article{Iliesiu:2024cnh,
    author = "Iliesiu, Luca V. and Levine, Adam and Lin, Henry W. and Maxfield, Henry and Mezei, M{\'a}rk",
    title = "{On the non-perturbative bulk Hilbert space of JT gravity}",
    eprint = "2403.08696",
    archivePrefix = "arXiv",
    primaryClass = "hep-th",
    doi = "10.1007/JHEP10(2024)220",
    journal = "JHEP",
    volume = "10",
    pages = "220",
    year = "2024"
}

@article{Stanford:2022fdt,
    author = "Stanford, Douglas and Yang, Zhenbin",
    title = "{Firewalls from wormholes}",
    eprint = "2208.01625",
    archivePrefix = "arXiv",
    primaryClass = "hep-th",
    month = "8",
    year = "2022"
}

@article{Almheiri:2013hfa,
    author = "Almheiri, Ahmed and Marolf, Donald and Polchinski, Joseph and Stanford, Douglas and Sully, James",
    title = "{An Apologia for Firewalls}",
    eprint = "1304.6483",
    archivePrefix = "arXiv",
    primaryClass = "hep-th",
    doi = "10.1007/JHEP09(2013)018",
    journal = "JHEP",
    volume = "09",
    pages = "018",
    year = "2013"
}

@article{Saad:2019pqd,
    author = "Saad, Phil",
    title = "{Late Time Correlation Functions, Baby Universes, and ETH in JT Gravity}",
    eprint = "1910.10311",
    archivePrefix = "arXiv",
    primaryClass = "hep-th",
    month = "10",
    year = "2019"
}

@article{Penington:2019kki,
    author = "Penington, Geoff and Shenker, Stephen H. and Stanford, Douglas and Yang, Zhenbin",
    title = "{Replica wormholes and the black hole interior}",
    eprint = "1911.11977",
    archivePrefix = "arXiv",
    primaryClass = "hep-th",
    doi = "10.1007/JHEP03(2022)205",
    journal = "JHEP",
    volume = "03",
    pages = "205",
    year = "2022"
}

@article{KourkoulouMaldacena:2017,
    author = "Kourkoulou, Ioanna and Maldacena, Juan",
    title = "{Pure states in the SYK model and nearly-$AdS_2$ gravity}",
    eprint = "1707.02325",
    archivePrefix = "arXiv",
    primaryClass = "hep-th",
    month = "7",
    year = "2017"
}

@article{LamMertensTuriaciVerlinde:2018,
    author = "Lam, Ho Tat and Mertens, Thomas G. and Turiaci, Gustavo J. and Verlinde, Herman",
    title = "{Shockwave S-matrix from Schwarzian Quantum Mechanics}",
    eprint = "1804.09834",
    archivePrefix = "arXiv",
    primaryClass = "hep-th",
    doi = "10.1007/JHEP11(2018)182",
    journal = "JHEP",
    volume = "11",
    pages = "182",
    year = "2018"
}

@article{Stanford:2020wkf,
    author = "Stanford, Douglas",
    title = "{More quantum noise from wormholes}",
    eprint = "2008.08570",
    archivePrefix = "arXiv",
    primaryClass = "hep-th",
    month = "8",
    year = "2020"
}

@article{Gu:2021xaj,
    author = "Gu, Yingfei and Kitaev, Alexei and Zhang, Pengfei",
    title = "{A two-way approach to out-of-time-order correlators}",
    eprint = "2111.12007",
    archivePrefix = "arXiv",
    primaryClass = "hep-th",
    doi = "10.1007/JHEP03(2022)133",
    journal = "JHEP",
    volume = "03",
    pages = "133",
    year = "2022"
}

@article{GoelLamTuriaciVerlinde:2019,
    author = "Goel, Akash and Lam, Ho Tat and Turiaci, Gustavo J. and Verlinde, Herman",
    title = "{Expanding the Black Hole Interior: Partially Entangled Thermal States in SYK}",
    eprint = "1807.03916",
    archivePrefix = "arXiv",
    primaryClass = "hep-th",
    doi = "10.1007/JHEP02(2019)156",
    journal = "JHEP",
    volume = "02",
    pages = "156",
    year = "2019"
}

@article{Sasieta:2023,
    author = "Sasieta, Martin",
    title = "{Wormholes from heavy operator statistics in AdS/CFT}",
    eprint = "2211.11794",
    archivePrefix = "arXiv",
    primaryClass = "hep-th",
    doi = "10.1007/JHEP03(2023)158",
    journal = "JHEP",
    volume = "03",
    pages = "158",
    year = "2023"
}

@article{BahChenMaldacena:2023,
    author = "Bah, Ibrahima and Chen, Yiming and Maldacena, Juan",
    title = "{Estimating global charge violating amplitudes from wormholes}",
    eprint = "2212.08668",
    archivePrefix = "arXiv",
    primaryClass = "hep-th",
    doi = "10.1007/JHEP04(2023)061",
    journal = "JHEP",
    volume = "04",
    pages = "061",
    year = "2023"
}

@article{SaadShenkerStanford:2018,
    author = "Saad, Phil and Shenker, Stephen H. and Stanford, Douglas",
    title = "{A semiclassical ramp in SYK and in gravity}",
    eprint = "1806.06840",
    archivePrefix = "arXiv",
    primaryClass = "hep-th",
    month = "6",
    year = "2018"
}

@article{Almheiri:2019qdq,
    author = "Almheiri, Ahmed and Hartman, Thomas and Maldacena, Juan and Shaghoulian, Edgar and Tajdini, Amirhossein",
    title = "{Replica Wormholes and the Entropy of Hawking Radiation}",
    eprint = "1911.12333",
    archivePrefix = "arXiv",
    primaryClass = "hep-th",
    doi = "10.1007/JHEP05(2020)013",
    journal = "JHEP",
    volume = "05",
    pages = "013",
    year = "2020"
}

@article{ChenIvoMaldacena:2024,
    author = "Chen, Yiming and Ivo, Victor and Maldacena, Juan",
    title = "{Comments on the double cone wormhole}",
    eprint = "2310.11617",
    archivePrefix = "arXiv",
    primaryClass = "hep-th",
    doi = "10.1007/JHEP04(2024)124",
    journal = "JHEP",
    volume = "04",
    pages = "124",
    year = "2024"
}

@article{Papadodimas:2012aq,
    author = "Papadodimas, Kyriakos and Raju, Suvrat",
    title = "{An Infalling Observer in AdS/CFT}",
    eprint = "1211.6767",
    archivePrefix = "arXiv",
    primaryClass = "hep-th",
    doi = "10.1007/JHEP10(2013)212",
    journal = "JHEP",
    volume = "10",
    pages = "212",
    year = "2013"
}

@article{VanRaamsdonk:2013sza,
    author = "Van Raamsdonk, Mark",
    title = "{Evaporating Firewalls}",
    eprint = "1307.1796",
    archivePrefix = "arXiv",
    primaryClass = "hep-th",
    doi = "10.1007/JHEP11(2014)038",
    journal = "JHEP",
    volume = "11",
    pages = "038",
    year = "2014"
}

@article{Papadodimas:2013jku,
    author = "Papadodimas, Kyriakos and Raju, Suvrat",
    title = "{State-Dependent Bulk-Boundary Maps and Black Hole Complementarity}",
    eprint = "1310.6335",
    archivePrefix = "arXiv",
    primaryClass = "hep-th",
    doi = "10.1103/PhysRevD.89.086010",
    journal = "Phys. Rev. D",
    volume = "89",
    pages = "086010",
    year = "2014"
}

@article{Susskind:2013lpa,
    author = "Susskind, Leonard",
    title = "{New Concepts for Old Black Holes}",
    eprint = "1311.3335",
    archivePrefix = "arXiv",
    primaryClass = "hep-th",
    year = "2013"
}

@article{Papadodimas:2015xma,
    author = "Papadodimas, Kyriakos and Raju, Suvrat",
    title = "{Local Operators in the Eternal Black Hole}",
    eprint = "1502.06692",
    archivePrefix = "arXiv",
    primaryClass = "hep-th",
    doi = "10.1103/PhysRevLett.115.211601",
    journal = "Phys. Rev. Lett.",
    volume = "115",
    pages = "211601",
    year = "2015"
}

@article{Akers:2022qdl,
    author = "Akers, Chris and Engelhardt, Netta and Harlow, Daniel and Penington, Geoff and Vardhan, Shreya",
    title = "{The black hole interior from non-isometric codes and complexity}",
    eprint = "2207.06536",
    archivePrefix = "arXiv",
    primaryClass = "hep-th",
    doi = "10.1007/JHEP06(2024)155",
    journal = "JHEP",
    volume = "06",
    pages = "155",
    year = "2024"
}

@article{Kontsevich:2021dmb,
    author = "Kontsevich, Maxim and Segal, Graeme",
    title = "{Wick Rotation and the Positivity of Energy in Quantum Field Theory}",
    eprint = "2105.10161",
    archivePrefix = "arXiv",
    primaryClass = "hep-th",
    doi = "10.1093/qmath/haab027",
    journal = "Quart. J. Math. Oxford Ser.",
    volume = "72",
    number = "1-2",
    pages = "673--699",
    year = "2021"
}

@incollection{Witten:2021nzp,
    author = "Witten, Edward",
    title = "{A Note on Complex Spacetime Metrics}",
    booktitle = "{Frank Wilczek: 50 Years of Theoretical Physics}",
    publisher = "World Scientific",
    pages = "245--280",
    doi = "10.1142/9789811251948_0020",
    eprint = "2111.06514",
    archivePrefix = "arXiv",
    primaryClass = "hep-th",
    year = "2022"
}

\bibliographystyle{utphys}

\end{document}